\documentclass[
    draft
]{agujournal2025}

\usepackage{url} 
\usepackage{lineno}
\usepackage{soul}
\usepackage{upgreek}
\usepackage{amsmath}
\usepackage{siunitx}
\usepackage[markup=underlined]{changes}

\newcommand{\mum}{\si{\um}}
\newcommand{\reff}{$r_\mathrm{eff}$}
\newcommand{\nice}{$n_\mathrm{ice}$}
\newcommand{\kext}{$k_\mathrm{ext}$}
\newcommand{\ls}{L\textsubscript{s}}

\graphicspath{{figures/}}
\journalname{JGR: Planets}

\begin{document}

%
%


\title{A Four Martian Years Climatology of the Vertical Properties of Martian Water Ice Clouds with TGO/ACS MIR}

%
%




\authors{
    Aurélien Stcherbinine\affil{1}, 
    Guillaume Petzold\affil{2}, 
    Franck Montmessin\affil{2}, 
    Mathieu Vincendon\affil{3}, 
    Michael Wolff\affil{4}, 
    Lucio Baggio\affil{2}, 
    Oleg Korablev\affil{5}, 
    Anna Fedorova\affil{5}, 
    Alexander Trokhimovskiy\affil{5}, 
    Gaetan Lacombe\affil{6}
    }


\affiliation{1}{IRAP, CNRS, Université de Toulouse, CNES, Toulouse, France}
\affiliation{2}{LATMOS/IPSL, UVSQ Université Paris-Saclay, CNRS, Sorbonne Université, Guyancourt, France}
\affiliation{3}{IAS, Université Paris-Saclay, CNRS, Orsay, France}
\affiliation{4}{Space Science Institute, Boulder, CO, USA}
\affiliation{5}{Space Research Institute (IKI), Moscow, Russia}
\affiliation{6}{CNES, Toulouse, France}





\authoraddr{%
                      Aurélien Stcherbinine, aurelien.stcherbinine@utoulouse.fr
                   }

\authorrunninghead{Ignored.} 




%
\keypoints%
    {Repeatable seasonal and latitudinal pattern for the clouds' properties over Martian Years 35 to 38.}
    {Around the aphelion, the altitude of the clouds varies over the day in the Northern and Southern hemispheres.}
    {The altitudes predicted for the clouds by the Mars Planetary Climate Model version 6 are in good agreement with the ACS MIR observations.}


\titlerunninghead{Ignored.}


\maketitle

%
%

%
%


\begin{abstract}
We use solar occultation data from the Mid-InfraRed (MIR) channel of the Atmospheric Chemistry Suite (ACS) instrument onboard the ExoMars Trace Gas Orbiter (TGO) to monitor the properties of Martian water ice clouds as a function of altitude over more than four Martian years (MYs), from L\textsubscript{s}~=~163$^\circ$ in MY~34 to L\textsubscript{s}~=~285$^\circ$ in MY~38. Using a methodology previously developed on a smaller dataset at the beginning of the mission, we retrieve the effective radii of the water ice crystals of the clouds, as well as their extinction, with a vertical resolution of a few kilometers.
We showed that the different MYs exhibit the same seasonal and latitudinal variations of the clouds' properties, with the maximum altitude for water ice varying sinusoidally between $\sim$~50~km at aphelion (L\textsubscript{s}~$\sim$~90$^\circ$) and $\sim$~80~km at perihelion (L\textsubscript{s}~$\sim$~270$^\circ$). The repeatability of the seasonal pattern highlights the unique impact of the Global Dust Storm (GDS) that occurred in MY~34, and which is the only time when ACS has detected clouds up to 100~km and above, i.e., 20~km higher than the maximum altitude during a regular year.
Plus, we observed a variation in the altitude of the clouds over the day during the first half of the year, which depends on the hemisphere.
Finally, we compare our results with the predictions of the latest version (6) of the Mars Planetary Climate Model (PCM), which shows a good agreement overall for the altitude of the clouds over MY~35 to MY~37.

\begin{plainlanguagesummary}
We use data returned by the Mid-InfraRed channel of the Atmospheric Chemistry Suite instrument onboard the ExoMars Trace Gas Orbiter mission to monitor the properties of Martian water ice clouds over more than four Martian Years (MYs). Our methodology allows us to retrieve the size of the water ice crystals and the opacity of the clouds as a function of altitude, with a vertical resolution of a few kilometers.
We showed that for MY~35 to MY~38, the altitude of the Martian clouds exhibits the same annual evolution of about 30~km over the year.
These observations contrast with the ones acquired during the Global Dust Storm that occurred over the summer of 2018 (MY~34), which is the only time when we have detected the presence of water ice up to 100~km above the surface.
We also showed that the altitude of the clouds varies between the morning and the evening during the first half of the year, and that this variation depends on the hemisphere of the planet.
Finally, we compared our results with the predictions of the Mars Planetary Climate Model, which shows a good agreement for the altitude of the clouds.
\end{plainlanguagesummary}

\end{abstract}


%
%

\section{Introduction}      \label{sec:intro}

    Among the components of the Martian atmosphere, aerosols, including dust and water ice clouds, play an important role in the current climate of the planet: by absorbing and scattering the incoming solar radiation, they affect the thermal structure of the atmosphere \cite{haberle_2011, madeleine_2011, madeleine_2012, navarro_2014a, wilson_2007, wilson_2008}.
    Water ice clouds are also a major actor in the current Martian water cycle: notably in the inter-hemispheric exchange of water that they transport with a different dynamic compared to that of water vapor \cite{clancy_1996, montmessin_2004, montmessin_2017}, plus, the formation of clouds affects the ability of water (or hydrogen) to be further mobilized and to escape from the planet, and recent studies have shown that the combination of the radiative effect of the clouds along to their microphysics also affect the atmospheric D/H ratio \cite{vals_2022a, rossi_2022}.
    The refining of the vertical representation of water ice clouds has strong effects on the modeling of the water cycle in global climate models \cite{vals_2018a}, and also on the total amount of water ice (column-integrated) retrieved from nadir observations \cite{stcherbinine_2025}.
    Thus, acquiring more constraints on the spatial and temporal distribution of the Martian water ice clouds, along with their physical properties (crystal effective radius, opacity) as a function of altitude, is of importance in improving our understanding and modeling of the Martian climate.

    Over the past years, Martian water ice clouds have been studied by several instruments using different geometries from orbit and from the surface of the planet. Nadir observations provide wider access to the spatial distribution of the clouds over the planet and have been widely used, either in the UV-Visible with the Mars Color Imager \cite<MARCI;\ e.g.,>{wolff_2019}, the Emirates eXploration Imager \cite<EXI;\ e.g.,>{wolff_2022}, the Imaging Ultraviolet Spectrograph \cite<IUVS;\ e.g.,>{connour_2024a} or the Nadir and Occultation for MArs Discovery \cite<NOMAD;\ e.g.,>{willame_2026}; thermal infrared with the Thermal Emission Spectrometer \cite<TES;\ e.g.,>{smith_2001a}, Thermal Emission Imaging System \cite<THEMIS;\ e.g.,>{smith_2003}, and Emirates Mars InfraRed Spectrometer \cite<EMIRS;\ e.g.,>{smith_2022, atwood_2022, atwood_2024, atwood_2025}; or (optical) infrared wavelengths with the Observatoire pour la Minéralogie, l'Eau, les Glaces et l'Activité \cite<OMEGA;\ e.g.,>{szantai_2021, olsen_2021}, Compact Reconnaissance Imaging Spectrometer \cite<CRISM;\ e.g.,>{vincendon_2011}, Spectroscopy for Investigation of Characteristics of the Atmosphere of Mars \cite<SPICAM;\ e.g.,>{mateshvili_2007, willame_2017}. However, these retrievals often require assumptions on the vertical structure of the atmosphere, in particular the altitude of the dust and water ice, which can have a significant impact on the retrieved amount of water ice \cite{stcherbinine_2025}.
    The information on the vertical distribution of the water ice properties can be accessed through the limb geometry using the OMEGA \cite<e.g.,>{vincendon_2011a, vincendon_2026}, CRISM \cite<e.g.,>{smith_2013, clancy_2019}, or Mars Climate Sounder \cite<MCS;\ e.g.,>{kleinbohl_2009, kleinbohl_2024} instruments, 
    or through solar occultation measurements
    with SPICAM \cite<e.g.,>{maattanen_2013, montmessin_2017a, fedorova_2024, fedorova_2026, willame_2017}, and now the Atmospheric Chemistry Suite \cite<ACS;>{stcherbinine_2020, stcherbinine_2022e, luginin_2020} and NOMAD \cite{liuzzi_2020, stolzenbach_2023a, stolzenbach_2023b, flimon_2025, streeter_2022} instruments on ExoMars Trace Gas Orbiter (TGO), that provide a high vertical resolution along with a greater sensitivity to detect the thinner clouds at high altitude.
    Finally, one aspect of the clouds that has been challenging to characterize is their local time evolution, as most orbiters only provide observations at given local times, depending on their orbit. The first access to the diurnal evolution of Martian clouds came from rover measurements, which provided this information locally \cite<e.g.,>{smith_2023a, toledo_2023, smith_2025}. Then, since 2021, the EMIRS and EXI instruments onboard the Emirates Mars Mission (EMM) have provided a new vision of the dynamics of the Martian clouds with near-global access to their full diurnal cycle over the entire planet \cite{amiri_2022, smith_2025a, atwood_2025, wolff_2022}.

    In this article, we use solar occultation measurements from the ACS instrument onboard ExoMars TGO to retrieve vertical profiles of the properties of the Martian water ice clouds (crystal size, extinction) over four Martian Years (MYs), from MY~34 to MY~38.
    This provides a new complete multi-year climatology of the Martian water ice clouds, which can be compared with the predictions of the most recent climate models.
    First, we describe in Section~\ref{sec:methods} the dataset and methods used in this study. Then Sections~\ref{sec:ls_variations} and \ref{sec:lat_variations} present the results of the monitoring of the vertical profiles of water ice clouds and atmospheric extinction over four Martian Years, and Section~\ref{sec:pcm_comp} compares the results retrieved from the ACS MIR observations to the predictions of the Mars Planetary Climate Model (PCM) \cite{forget_2022}. Finally, Section~\ref{sec:conclusion} summarizes the main points of this study.

\section{Data and Methods}      \label{sec:methods}
    The Atmospheric Chemistry Suite (ACS) instrument is a set of three spectrometers onboard the ExoMars Trace Gas Orbiter (TGO) ESA-Roscosmos mission, which has been conducting science operations since March 2018 \cite{korablev_2018, korablev_2019, vandaele_2019}. The Mid-InfraRed (MIR) channel is a high-resolution, cross-dispersion echelle spectrometer dedicated to solar occultation (hereafter "SO") geometry. Each observation covers an approximately 300~nm wide spectral interval selected between 2.3 and 4.2~\mum, which is set by rotating the secondary grating to one of the 10 positions \cite{korablev_2018, trokhimovskiy_2015a}. The cross-dispersion optical scheme produces 10 to 21 stacked diffraction orders. The number and separation between the displayed orders depend on the secondary grating position. Considering the instantaneous angular field of view of the detector and its displacement during the integration time for each spectrum, ACS MIR provides a sampling of the Martian atmosphere with a vertical resolution of $\sim$2.5~km.
    
\begin{figure}[htbp]
        \centering
        \includegraphics[width=\textwidth]{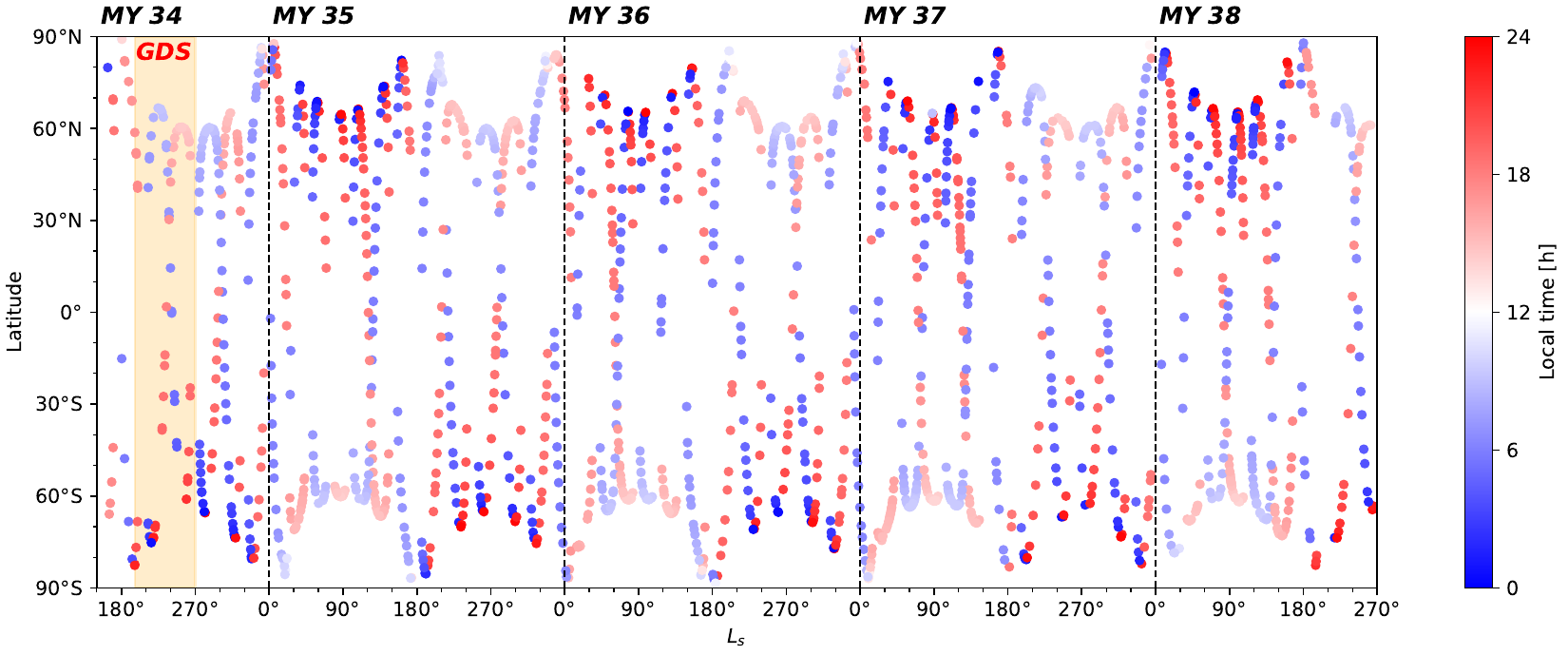}
        \caption{Spatial (latitude) and temporal (\ls{} and local time) distribution of the 1743 ACS MIR
            position 12 observations used in this study. Data are ranging from \ls~=~163$^\circ$ (MY 34) to
            \ls~=~265$^\circ$ (MY 38), i.e., from April 2018 to April 2026.
            The orange region corresponds to the period of the 2018/MY 34 Global Dust Storm.}
        \label{fig:distrib_acs}
    \end{figure}

    We use the new Level 2B transmittance data processed at LATMOS, through ratios to measurements acquired beyond the limits of the aerosols in the Martian atmosphere, and include a better correction of the instrumental straylight. Data calibration and geometry calculations are described in \citeA{trokhimovskiy_2020} and \citeA{olsen_2021a}.
    The spatial (latitude) and temporal (\ls, local time) distribution of the observations used in this study is shown in Figure~\ref{fig:distrib_acs}. The dataset consists of 1743 ACS MIR observations, spanning from \ls~=~163$^\circ$ in MY~34 to \ls~=~265$^\circ$ in MY~38, which corresponds to the observations acquired in position 12 between April 2018 and April 2026. Due to the SO geometry, observations naturally occur near dawn and twilight, i.e., at the terminator.

\begin{figure}[htbp]
        \centering
        \includegraphics[width=\linewidth]{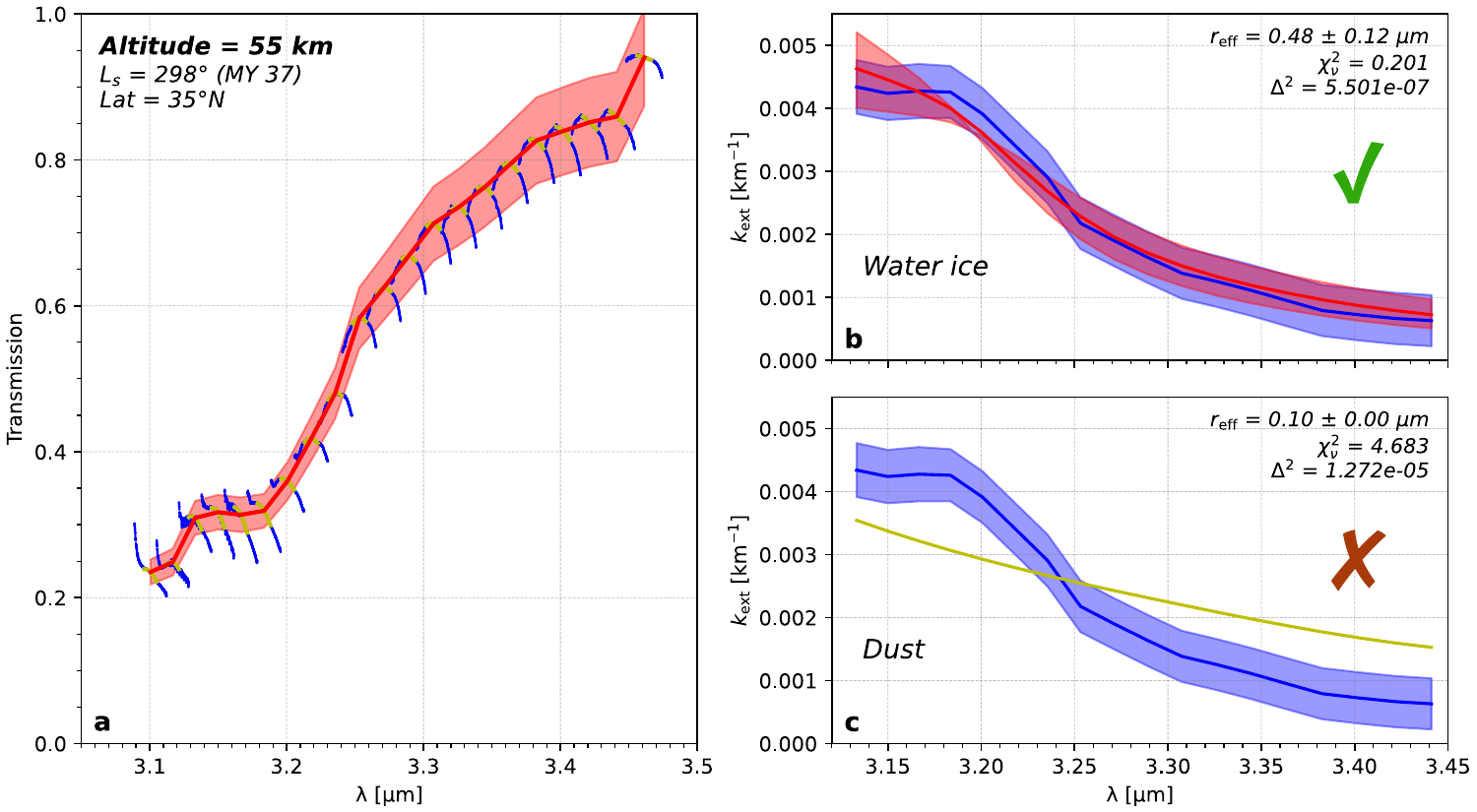}
        \caption{Extraction of the spectral continuum of the ACS MIR observation ORB029771\_N1 at 50~km, and fitting of the models on the derived extinction spectrum, as described in \citeA{stcherbinine_2020} and \citeA{stcherbinine_2022e}.}
        (a) Correction steps for the extraction of the spectral continuum. In blue the initial data, in yellow the polynomial fits of the 200 points from the center of each diffraction order (third iteration), and in red the extracted continuum (one point per diffraction order) with the associated uncertainties in the red shadowed regions.
        (b) Results of the water ice fitting algorithm on the derived extinction spectrum obtained through onion-peeling vertical inversion (blue). The red line represents the best fit using the water ice model, and the red shadowed area the other models that passed the fit quality criterion, which define the uncertainties on the retrieved \reff{} value.
        (c) Same as (b) but for dust models (in yellow). As dust is unable to provide an acceptable fit that reproduces the observed extinction spectrum, the water ice cloud detection is confirmed.
        \label{fig:etapes_correction}
    \end{figure}

    Following the methodology described in \citeA{stcherbinine_2020} and \citeA{stcherbinine_2022e}, we extract the spectral continuum using one point per diffraction order for each ACS MIR spectrum acquired in the so-called position~12, which provides observations in the 3.1--3.4~\mum{} spectral range \cite{korablev_2018}, to access the clouds' properties through the study of the 3~\mum{} water ice absorption band (Figure~\ref{fig:etapes_correction}a). Then, we use an onion-peeling vertical inversion \cite{goldman_1979} to convert the total optical depth integrated along the line of sight ($\tau = -\log(\mathrm{Tr})$, where Tr is the atmospheric transmittance measured by ACS MIR) below the haze top into the extinction coefficient \kext{} for each wavelength (cf. section~2 of \citeA{stcherbinine_2020}).
    Then, we apply the algorithm described in section~2.3 of \citeA{stcherbinine_2022e} to detect the altitudes where water ice clouds are present in the Martian atmosphere for each ACS MIR profile, and retrieve the size of their crystals at every altitude, by comparing the extinction spectra with theoretical extinction coefficients for both dust and water ice particles (panels b \& c of Figure~\ref{fig:etapes_correction}), assuming spherical particles with a gamma size distribution \cite{hansen_1974} and an effective variance of 0.1 \cite<e.g.,>[and references contained within]{wolff_2017}.
    The refractive indices for water ice are taken from \citeA{iwabuchi_2011} at a temperature of 220~K, which is believed to be relevant for the lower atmosphere of Mars. However, because we both assume spherical shapes for the particles and use a single temperature for all profiles as a simplification hypothesis, the choice of the refractive indices should be less significant.
    
    In addition to the size, we now also extract the number density of the water ice crystals \nice{} (molecules/cm$^3$) at each altitude where they are detected, which is retrieved when finding the extinction cross section $C_\mathrm{ext}$ that provides the best fit for the atmospheric extinction 
    ($k_\mathrm{ext} = n_\mathrm{ice} \times C_\mathrm{ext}$) 
    as described in Section~3.2 of \citeA{stcherbinine_2020}.
    Then, we computed the density of atmospheric ice at each altitude 
    $\rho_\mathrm{cloud}$ (cf equation~(\ref{eq:rho_cld}), with $\rho_\mathrm{ice}$ the density of water ice) and divided it by the Mars atmospheric density ($\rho_\mathrm{atm}$) at the corresponding altitude obtained from the Planetary Climate Model \cite<PCM,>{forget_1999} at the exact time and location of the ACS MIR observation (cf. Section~\ref{sec:pcm_comp}) to obtain the mass mixing ratio of the water ice clouds.
    And we converted it into the water ice volume mixing ratio (VMR) through the molar mass of H\textsubscript{2}O and CO\textsubscript{2} following equation~(\ref{eq:vmr}).

    \begin{equation}    \label{eq:rho_cld}
        \rho_\mathrm{cloud} = n_\mathrm{ice} \times \frac{4}{3}\, \pi\, {r_\mathrm{eff}}^3 \times \rho_\mathrm{ice}
    \end{equation}
    

    
    \begin{equation}    \label{eq:vmr}
        \mathrm{VMR}_\mathrm{cloud} = \frac{\rho_\mathrm{cloud}}{\rho_\mathrm{atm}} \times \frac{M_\mathrm{CO_2}}{M_\mathrm{H_2O}}
    \end{equation}

    In the following, a "profile" refers to one set of ACS MIR observations from the surface to the haze top, while a "cloud" corresponds to contiguous water ice detections within a profile.
    As a consequence of this definition, we consider here that as soon as there are water ice crystals detected in the atmosphere, there is a cloud, regardless of the optical thickness or amount of water ice crystals. Thus the term "cloud" will encompass all atmospheric water ice, including thin hazes that can be detected thanks to the high sensitivity of ACS MIR and the SO geometry, with VMR ranging from $10^{-2}$ to 540~ppmv. The main limitation to keep in mind is that due to the narrow spectral range of the position~12 of ACS MIR and the conservative approach we decided to use, we will not be able to detect the clouds layers composed by crystals larger than $\sim$3~\mum, or if they are mixed with dust particles \cite{stcherbinine_2022e}. This can notably be the case of some thick clouds at low altitudes, which will not be captured by our algorithm.
    However, one should note that previous cloud retrievals with ACS MIR published in \citeA{stcherbinine_2022e} have been compared with other datasets in different geometries, including observations from the surface of the planet by the Perseverance rover \cite{toledo_2024a}, or OMEGA limb observations \cite{vincendon_2026}, and that these studies showed a good agreement between their clouds and the ones from ACS MIR.
    
    As this dataset includes a reprocessing of the observations made before mid-MY~36 previously published in \citeA{stcherbinine_2022e}, we provide in the supplementary material a comparison between the old and new versions of the profiles from \ls~=~135$^\circ$ in MY~35 to \ls~=~190$^\circ$ in MY~36. Apart from an altitude shift which led the new profiles to be up to a few km above the old ones, coming from a recalibration of the geometry used in the SPICE kernels \cite{acton_1996}, the two versions of the profiles are consistent at 99\% with differences in the retrieved values lower than their associated combined uncertainties.

\section{Seasonal and interannual variations}    \label{sec:ls_variations}
    
    For each Martian Year (MY), we separate the observations acquired in the equatorial and mid-latitudes (between $60^\circ$S and $60^\circ$N, center column in Figures~\ref{fig:clouds_multi_my} \& \ref{fig:kext_multi_my}) from those acquired under respectively Southern (left column) and Northern (right column) latitudes. This distinction has been made in order to delineate the seasonal variations \cite{forget_1999, heavens_2011a, jaquin_1986, maattanen_2013, montmessin_2006, smith_2013, clancy_2019} from the latitudinal dependency of the clouds that will be discussed in section~\ref{sec:lat_variations}.

    \subsection{Clouds monitoring}     \label{sec:ls_clouds_monitoring}

        \begin{figure}[htbp]
            \centering
            \includegraphics[width=\linewidth]{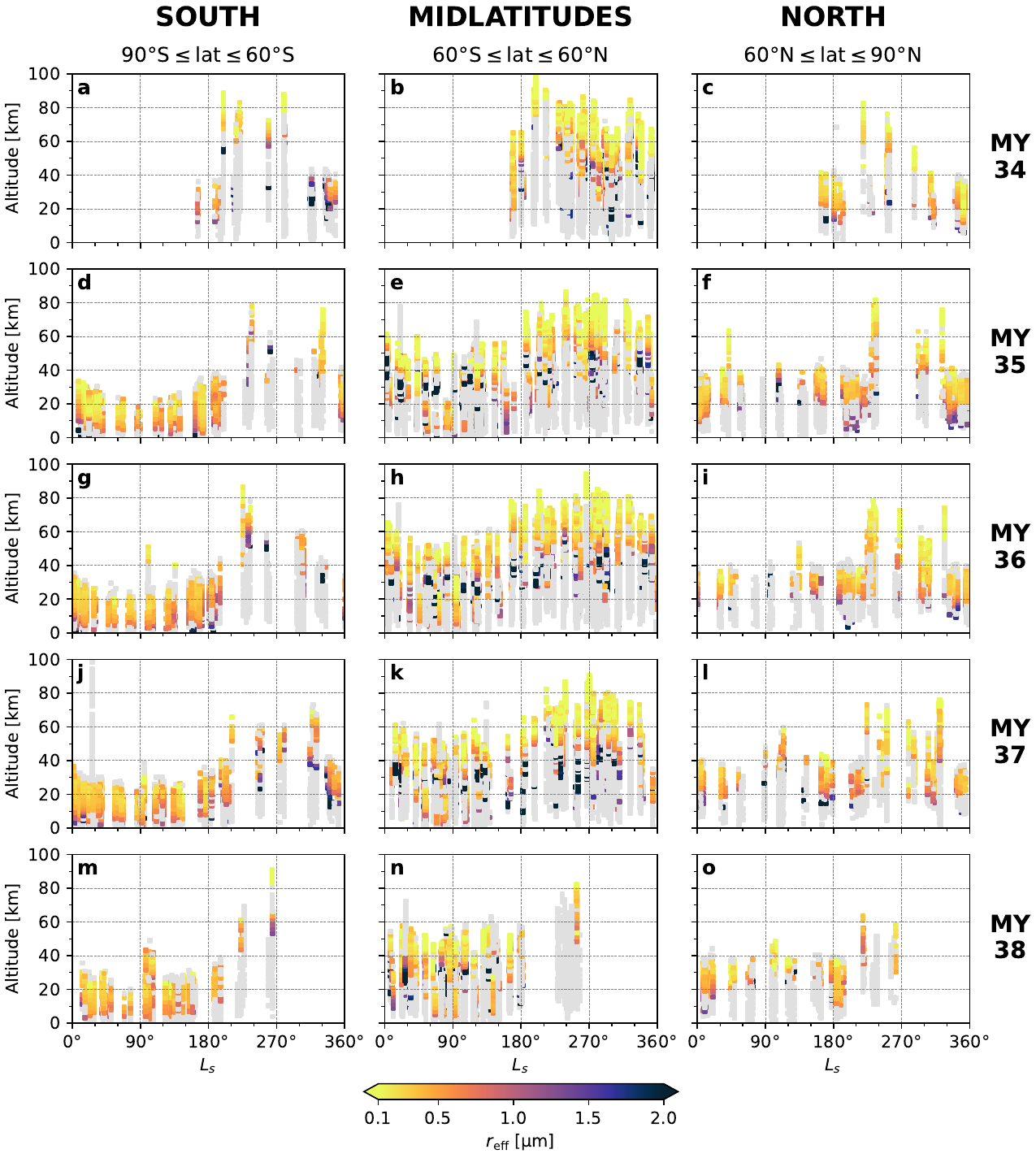}
            \caption{Vertical profiles of water ice clouds in the Martian atmosphere as observed by ACS MIR from April 2018 (\ls~=~$163^\circ$, MY 34) to April 2026 (\ls~=~$265^\circ$, MY 38). Each panel represents the profiles grouped by ranges of latitude (North/Equatorial/South) and Martian years.
            Observations without water ice detections are in gray.}
            \label{fig:clouds_multi_my}
        \end{figure}

        \begin{figure}[htbp]
            \centering
            \includegraphics[width=\linewidth]{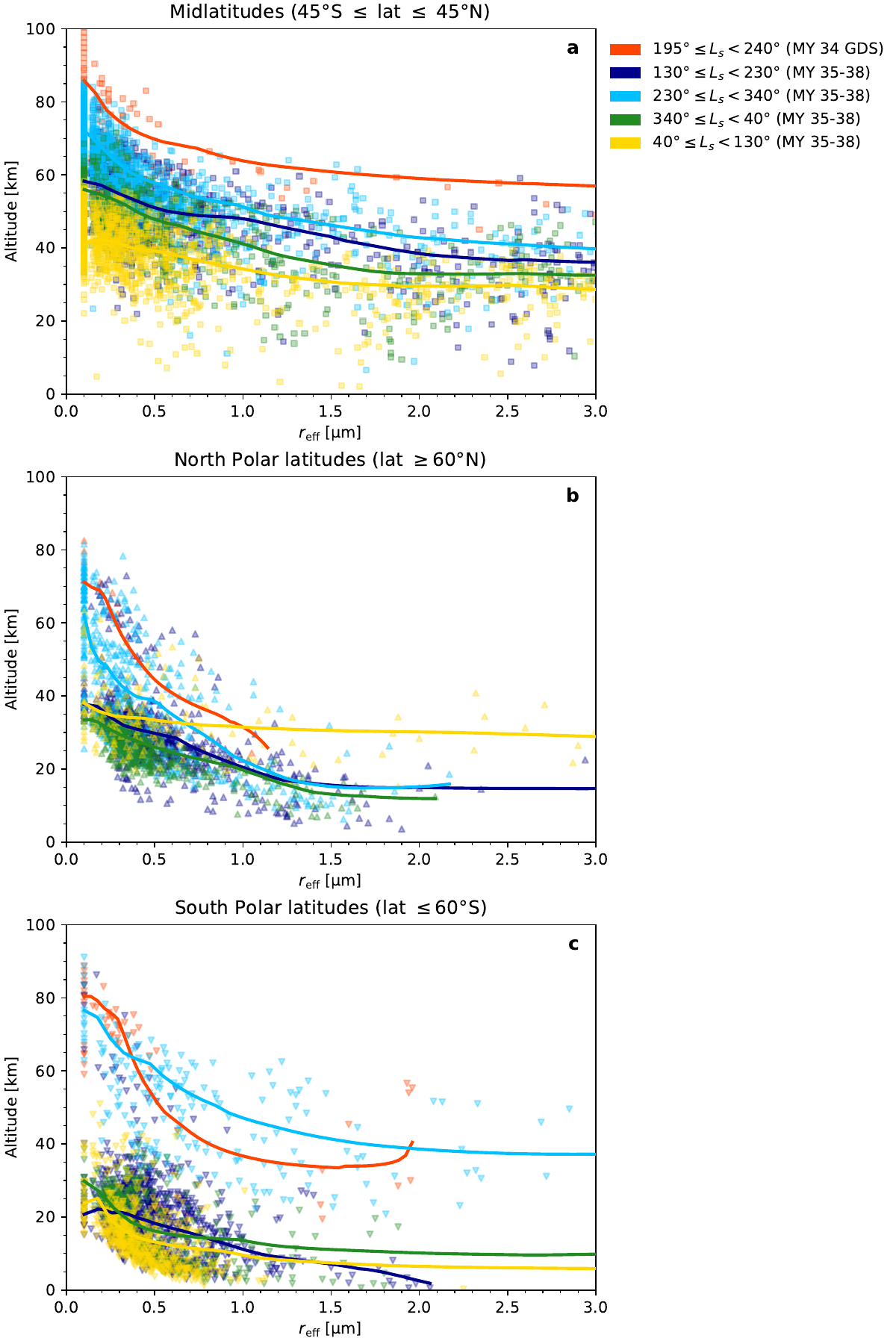}
            \caption{Distribution and size of the water ice crystals within the clouds as a function of their altitude 
                and \ls{} observation for three ranges of latitude: 
                midlatitudes (panel a) and northern (panel b) and southern polar latitudes (panel c). 
                The solid lines show the average trend for each range of \ls. 
                Observations acquired during the MY 34 global dust storm (GDS) are shown in red for comparison with data from non-GDS years (MYs 35 to 38).}
            \label{fig:alt_reff_tendances}
        \end{figure}

        Figure~\ref{fig:clouds_multi_my} shows the vertical profiles of the water ice clouds crystal size (\reff) derived from ACS MIR data from \ls~=~163$^\circ$ (MY~34) to \ls~=~265$^\circ$ (MY~38), sorted by MY and latitude bin. 
        We observe that apart from MY~34 (panels a to c, line 1), which features the Global Dust Storm (GDS) between \ls~$\sim~200^\circ$ and \ls~$\sim~280^\circ$, the following MYs (panels d to o, lines 2-5) exhibit similar patterns in the seasonal variations of the water ice clouds for each latitude bin. This highlights the specific impact of the MY~34 GDS on the Martian clouds, which is the only time when water ice crystals have been observed up to 100~km \cite{stcherbinine_2020, luginin_2020, liuzzi_2020, stolzenbach_2023b}, and allows us to combine the MYs~35 to 38 to increase the statistics when discussing the properties of the clouds at a given season (Figures~\ref{fig:alt_reff_tendances}, \ref{fig:reff_lat_loct} \& \ref{fig:kext_lat_loct}).

        In the midlatitudes (i.e., between $60^\circ$S and $60^\circ$N), we observe that the maximum altitude of the clouds varies sinusoidally over the year for MY~35 to MY~37 (panels e, h \& k), moving from $\sim$50~km around the aphelion (\ls~$\sim$~90$^\circ$) up to $\sim$80~km during the perihelion (\ls~$\sim$~270$^\circ$). This sinusoidal annual variation follows that of the atmospheric temperature \cite{belyaev_2022, forget_1999, millour_2022}, which is coherent with the fact that if the temperature of the atmosphere increases, then the clouds are expected to form at higher altitudes, where the atmospheric temperature will be more favorable for water to condense \cite{montmessin_2004, navarro_2014a}. Plus, when the atmospheric temperature increases, it also increases the atmospheric scale height, so all the components (gas and aerosols) tend to be more present at higher altitudes \cite{fedorova_2009}.
        
        If the top of the clouds is populated by small particles (typically \reff~$\leq$~0.1~\mum) all over the year, the size of the crystals increases when the altitude decreases as previously reported in several studies \cite<e.g.,>[and references contained within]{stcherbinine_2022e}, but we can see in Figure~\ref{fig:alt_reff_tendances} that the amplitude of the annual altitude variations vary with the size of the water ice crystals. Indeed, the trends represented as solid lines in Figure~\ref{fig:alt_reff_tendances}a show that if the clouds are detected at higher altitudes around perihelion (light blue line) compared to aphelion season (yellow line) for a given size of crystals, the increase is most pronounced for smaller sizes than for larger crystals: 30~km for \reff~$\leq$~0.1~\mum, but only 15~km for \reff~=~1.5~\mum{} and 12~km for \reff~=~2.5~\mum.
        We also note that the two other trends for MYs~35 to 38 (green and dark blue lines) are located between the yellow and cyan ones (which correspond respectively to the perihelion and aphelion seasons). This is expected as they correspond to intermediate seasons when the altitude of the clouds is increasing when going from aphelion to perihelion (\ls~$\sim$~130$^\circ$--230$^\circ$), or respectively decreasing between perihelion and aphelion (\ls~$\sim$~340$^\circ$--40$^\circ$), as it can be seen on panels e, h \& k of Figure~\ref{fig:clouds_multi_my}.

        The seasonal trends are different in the polar regions (latitudes north of 60$^\circ$N or south of 60$^\circ$S), with specific features in each hemisphere.
        In the southern hemisphere (left column of Figure~\ref{fig:clouds_multi_my} and panel c of Figure~\ref{fig:alt_reff_tendances}), we observe a decrease in the altitude of the clouds around aphelion, which corresponds to the Southern winter: while clouds are detected up to 35~km at \ls~=~0$^\circ$, they are confined below 20-25~km at \ls~$\sim$~90$^\circ$, before going back up to 35~km at \ls~=~180$^\circ$ (Southern spring). Then, the altitude of the clouds quickly increases at \ls~$\sim$~210--230$^\circ$ to typically reach 80~km during the perihelion season, which are altitudes similar to the ones that can be observed in the mid-latitudes at the same season (panels c, h \& k of Figure~\ref{fig:clouds_multi_my}). 
        This strong increase in the clouds' altitude of about 40~km is correlated with the rise in the dust activity and atmospheric temperature that occurs at this time of the year \cite{smith_2008, montabone_2015, smith_2025a}. Thus, we can note some variability between the different Martian years as this rise occurred at \ls~$\sim$~230$^\circ$ in MY~35, \ls~$\sim$~220$^\circ$ in MY~36, and \ls~$\sim$~210$^\circ$ in MY~37, which corresponds to the onset of the so-called "A-storm" regional dust event \cite{kass_2016} for each of these years at latitudes of 60$^\circ$S \cite{montabone_2024, smith_2025a, martin-rubio_2024}.
        
        In the northern hemisphere (right column of Figure~\ref{fig:clouds_multi_my} and panel b of Figure~\ref{fig:alt_reff_tendances}), the aphelion season corresponds to the local summer, so it is associated with a temperature increase along with a larger amount of water vapor coming from the sublimation of the seasonal North polar cap (NPC). However, we do not observe a significant variation in cloud altitude between \ls~=~0$^\circ$ and \ls~=~200$^\circ$. 
        We observe around the perihelion profiles with water ice clouds detected up to 60 to 80~km between \ls~$\sim$~225$^\circ$ and \ls~$\sim$~330$^\circ$. These profiles are associated with measurements acquired under latitudes between 60$^\circ$N and 70$^\circ$N (cf. Figure~\ref{fig:distrib_acs}), so they are on the edge of the Northern Response to the dust activity and temperature increase in the mid-latitudes and Southern hemisphere \cite{kass_2016}.
        Then, from \ls~$\sim$~330$^\circ$, the altitude of the clouds suddenly decreases so they are confined below 40~km. But this is actually associated with observations acquired at higher latitudes (cf. Figure~\ref{fig:distrib_acs}), which prevents us from distinguishing, in this case, between seasonal and latitudinal effects, as we do not compare observations acquired under the same latitudes.
        
        The identification of the annual trends for the altitude of the water ice clouds with \ls{} over three full MYs (35--37) and their interannual variations highlights the specificity of the behavior of the clouds during the Global Dust Storm in MY~34, and strengthens the results reported in \citeA{stcherbinine_2022e} based on the comparison between MY~34 and MY~35. Indeed, the detections of water ice at altitudes as high as 100~km at \ls~=~200$^\circ$ in MY~34 are unique over the whole dataset, as no other clouds have been detected that high during the other MYs. We can also note that the rise in the altitude of the clouds in the South polar regions occurred earlier in MY~34 (panel a) compared to the other MYs (panels d, g \& j), due to the GDS starting a bit before \ls~=~200$^\circ$ \cite{montabone_2020}. Regarding the detections of large particles (\reff~$\sim$~2~\mum) around 55-60~km in the Southern regions during the GDS, we can see in Figure~\ref{fig:alt_reff_tendances}c that if such crystals can be observed at these altitudes, it would happen later in the year (cyan triangles).
        These detections of large water ice crystals up to 60~km during a non-GDS perihelion season are of interest, notably regarding the Earth-based detection of an atypical cloud on Mars at \ls~=~316$^\circ$ (MY~34), which has been estimated to be composed of particles larger than 1~\mum{} and located at altitudes above $\sim$75~km \cite{lilensten_2022}.
        Even if this Earth-based detection by amateur astronomers comes with large error bars, it points towards a very atypical water ice cloud system with crystal sizes larger than what has been observed by ACS MIR at this altitude. The regular detections by ACS MIR of water ice clouds with crystals larger than 1~\mum{} up $\sim$60~km at this time of the year show a significant rise of the altitude of large crystals at this period in the Southern hemisphere, which could be compared to this specific case to help understanding the mechanism that led to the formation of this atypical cloud.

    \subsection{Aerosols extinction}     \label{sec:ls_kext}
    
        \begin{figure}[htbp]
            \centering
            \includegraphics[width=\linewidth]{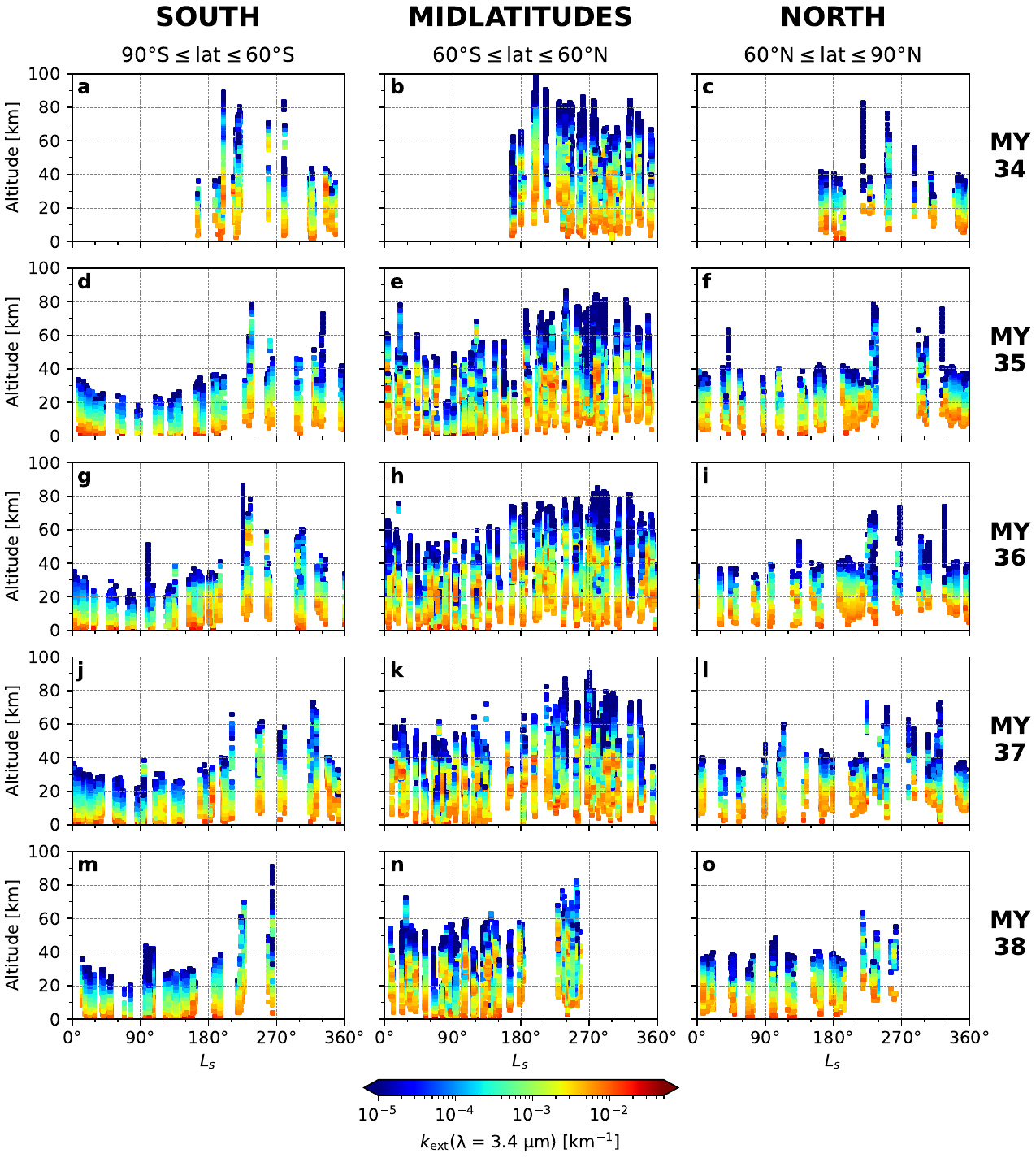}
            \caption{Vertical profiles of the measured extinction of the Martian atmosphere (\kext~=~$\mathrm{d} \tau / \mathrm{d} z$) at 3.4~$\upmu$m as observed by ACS MIR from April 2018 (\ls~=~$163^\circ$, MY 34) to April 2026 (\ls~=~265$^\circ$, MY 38). Each panel represents profiles grouped by latitude ranges (North/Equatorial/South) and Martian years.}
            \label{fig:kext_multi_my}
        \end{figure}

        \begin{figure}[htbp]
            \centering
            \includegraphics[width=\linewidth]{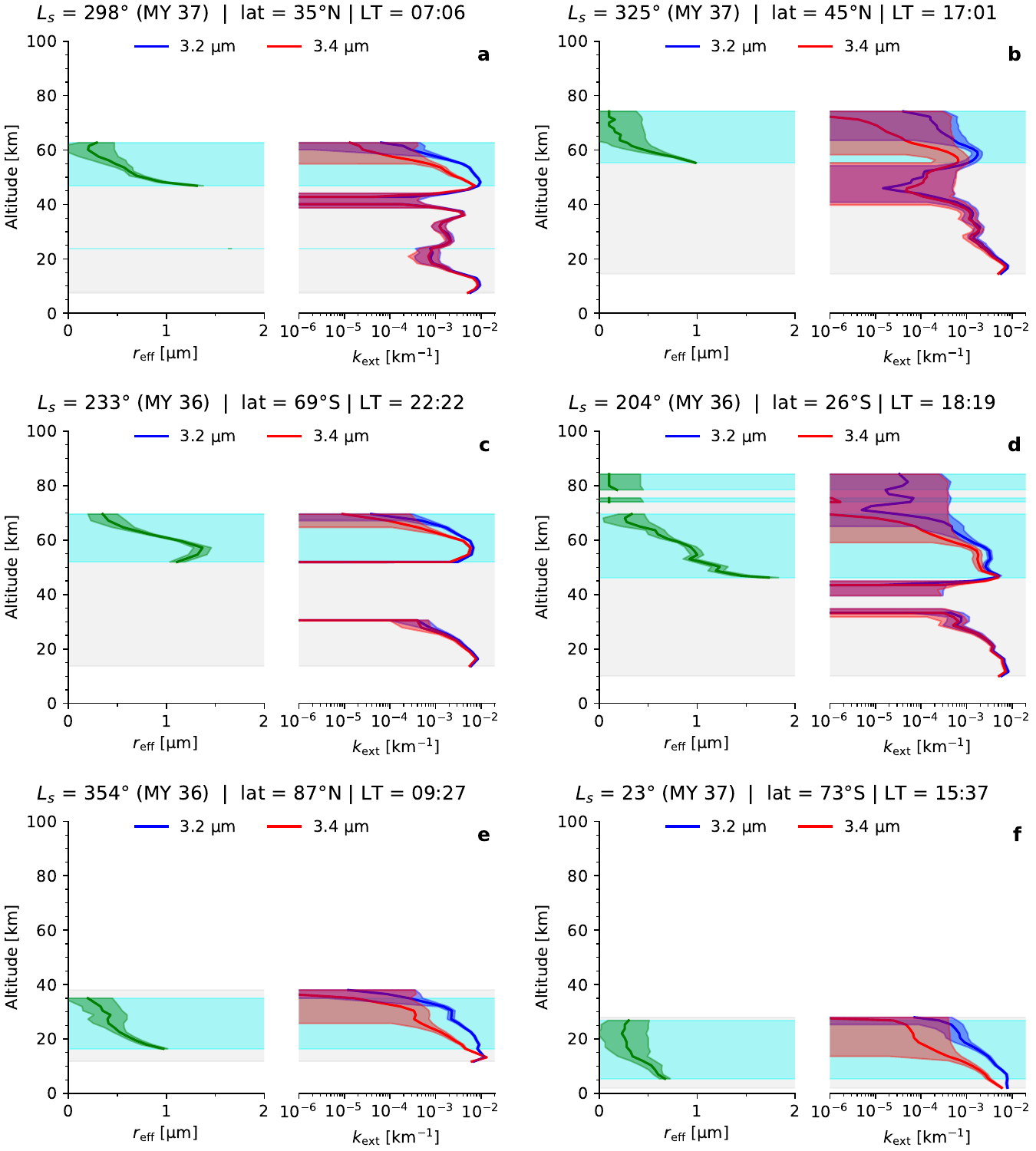}
            \caption{Vertical profiles of the water ice crystal size \reff{} (left) and the atmospheric extinction coefficient \kext{} (right) at $\lambda~=~3.2~\upmu$m (blue) and $\lambda~=~3.4~\upmu$m (red) from six different ACS MIR observations acquired over MY~36 and MY~37. The light blue areas represent the altitudes where water ice clouds have been identified.}
            \label{fig:reff_kext_profiles}
        \end{figure}

        In addition to the cloud detections and water ice particle size retrievals, the SO geometry used by ACS MIR provides us with direct access to the atmospheric extinction as a function of altitude. This product is already derived for all wavelengths as part of our water ice retrieval algorithm, as stated in Section~\ref{sec:methods} and described in \citeA{stcherbinine_2020, stcherbinine_2022e}.
        The extinction coefficient is an important atmospheric parameter for the aerosols as it is related to the amount of particles in the atmosphere, 
        and therefore how the particles will couple radiatively with the atmosphere
        \cite{gierasch_1972, madeleine_2011, madeleine_2012, montmessin_2002a}.
        
        Figure~\ref{fig:kext_multi_my} shows the vertical profiles of the atmospheric extinction coefficient \kext{} at 3.4~\mum{} acquired by ACS MIR from \ls~=~$163^\circ$ (MY~34) to \ls~=~$265^\circ$ (MY~38), sorted by MYs and latitude bins, similarly to Figure~\ref{fig:clouds_multi_my} for the water ice clouds.
        The choice of 3.4~\mum{} for the wavelength, which is located on the edge of the 3~\mum{} absorption band of the water ice, makes it less sensitive to the crystal size of the water ice clouds, and thus provides a better indicator of the overall atmospheric extinction by all the aerosols, including both water ice and dust.
        Figure~\ref{fig:reff_kext_profiles} shows six individual vertical profiles obtained from ACS MIR observations at different \ls, latitudes, and local times. Each panel shows on the left the altitudes where water ice clouds have been detected along with the size of the crystals, and on the right the \kext{} values at 3.2 and 3.4~\mum. 
        
        We observe in Figure~\ref{fig:kext_multi_my} that in the polar regions (left and right columns), the atmospheric extinction decreases when the altitude increases for a single cloud layer, except during the perihelion season (\ls$\sim$~230$^\circ$--330$^\circ$) where a second high-extinction layer can appear at higher altitudes, as also seen by NOMAD on TGO and SPICAM on MEX \cite{flimon_2025, fedorova_2026}.
        See for instance panel c of Figure~\ref{fig:reff_kext_profiles} with a profile acquired at \ls~=~233$^\circ$ in MY 36 at 69$^\circ$S, which exhibits two distinct extinction layers: one from the surface to 30~km, and a second from 50~km to 70~km. We can see that water ice is detected here only in the upper layer with crystal sizes ranging from 0.3 to 1.4~\mum. In the lower layer, the extinctions at 3.2~\mum{} and 3.4~\mum{} are close to each other, indicating flat extinction spectra at these altitudes, which can be associated either to dust or large water ice crystals (cf. Section~\ref{sec:methods} and \citeA{stcherbinine_2020}). The formation of this upper cloud layer might be related to the presence of the descending branch of the Hadley cell in these Northern latitudes during the Northern winter, while the lower layer corresponds to the polar vortex. The distinction of these two atmospheric convective cells explains the separation observed between the cloud layers. This will be discussed in more detail in Section~\ref{sec:pcm_comp}.
        Otherwise, if we focus on the vertical extent of the main lower extinction layer in the polar regions, we can see that it follows a sinusoidal trend over the year in the Southern hemisphere, with \kext~=~$10^{-3}$~km$^{-1}$ reached between 5 and 10~km at \ls~=~90$^\circ$, and between 25 and 30~km at \ls~=~270$^\circ$.
        The pattern is less clear in the Northern hemisphere as the haze top altitude remains stable around 40~km across the year except during the dusty perihelion season between \ls~=~230$^\circ$ and \ls~=~330$^\circ$, where we observe an increase of the haze top altitude up to 70~km, with the apparition of the upper layer previously discussed.

        In the midlatitudes (center column of Figure~\ref{fig:kext_multi_my}), the vertical profiles of atmospheric extinction with altitude follow a sinusoidal trend over the year, similarly to what has been previously observed by ACS and NOMAD on TGO, or SPICAM on MEX \cite{stcherbinine_2022e, streeter_2022, flimon_2025, maattanen_2013, fedorova_2026}. The upper extent of the aerosols rises from $\sim$~50~km at \ls~$\sim$~70$^\circ$, up to $\sim$~85~km at \ls~$\sim$~270$^\circ$.
        We also note the presence of a second high-extinction layer around 40-50~km in several profiles around perihelion, in agreement with what has been observed by NOMAD UVIS and reported in \citeA{flimon_2025}. 
        This will be discussed in more detail in Sections~\ref{sec:lat_kext} \& \ref{sec:pcm_comp}.

\section{Latitudinal trends and local time variations}   \label{sec:lat_variations}

    \subsection{Clouds monitoring}     \label{sec:lat_clouds_monitoring}
    
        \begin{figure}[htbp]
            \centering
            \includegraphics[width=0.85\linewidth]{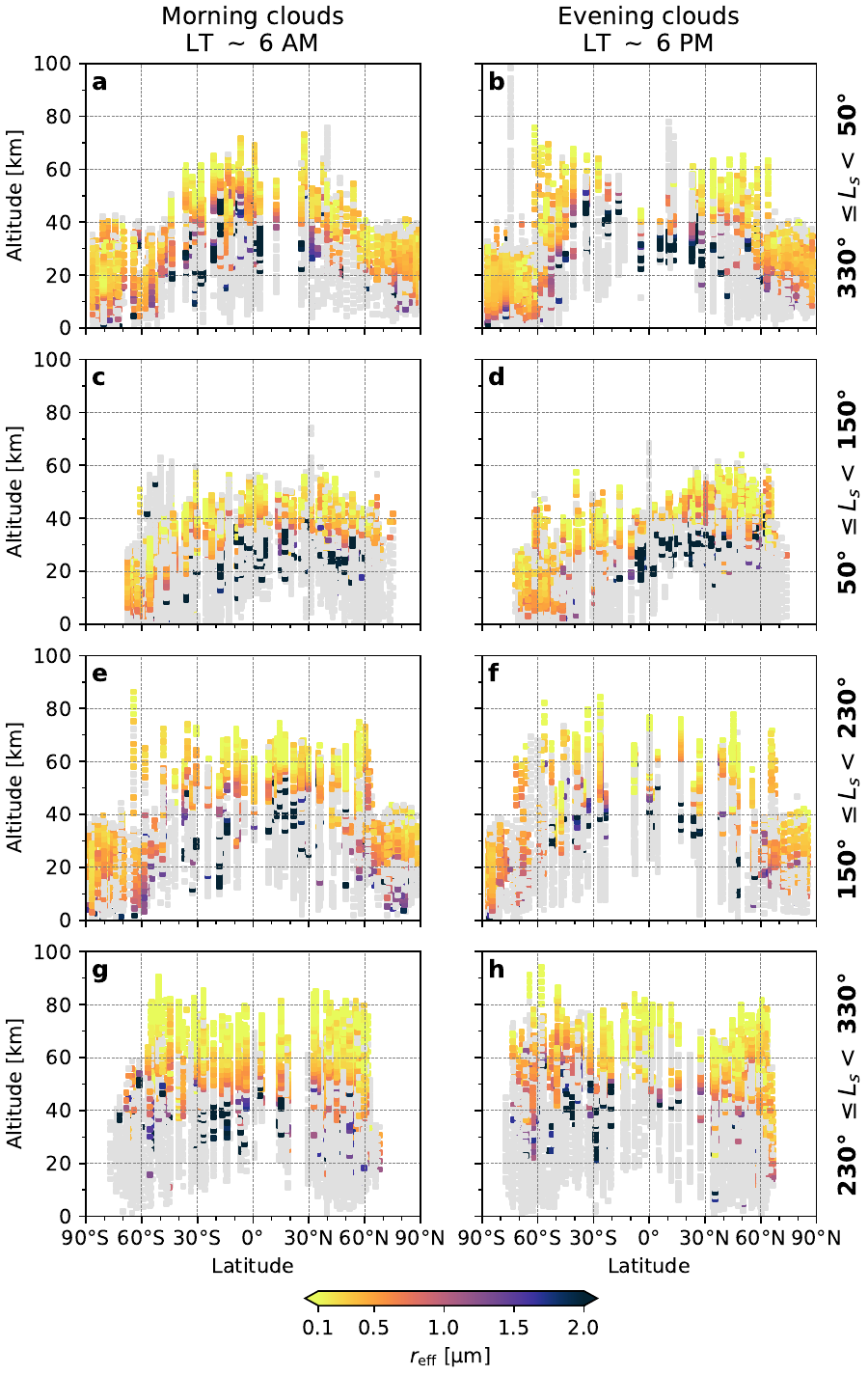}
            \caption{Vertical profiles of water ice clouds in the Martian atmosphere as observed by ACS MIR from March 2019 (\ls~=~$0^\circ$, MY 35) to April 2026 (\ls~=~$265^\circ$, MY 38). Each panel represents the profiles grouped by ranges of \ls{} and local time. Panels a, c, e \& g show the profiles acquired between 00:00 and 12:00 (morning clouds), and panels b, d, f \& g show the profiles acquired between 12:00 and 23:59 (evening clouds). Note that due to the characteristics of the solar occultation geometry, most of the morning observations are located around 06:00, and most of the evening observations around 18:00.
            Observations without water ice detections are in gray.}
            \label{fig:reff_lat_loct}
        \end{figure}
    
        \begin{figure}[htbp]
            \centering
            \includegraphics[width=0.95\linewidth]{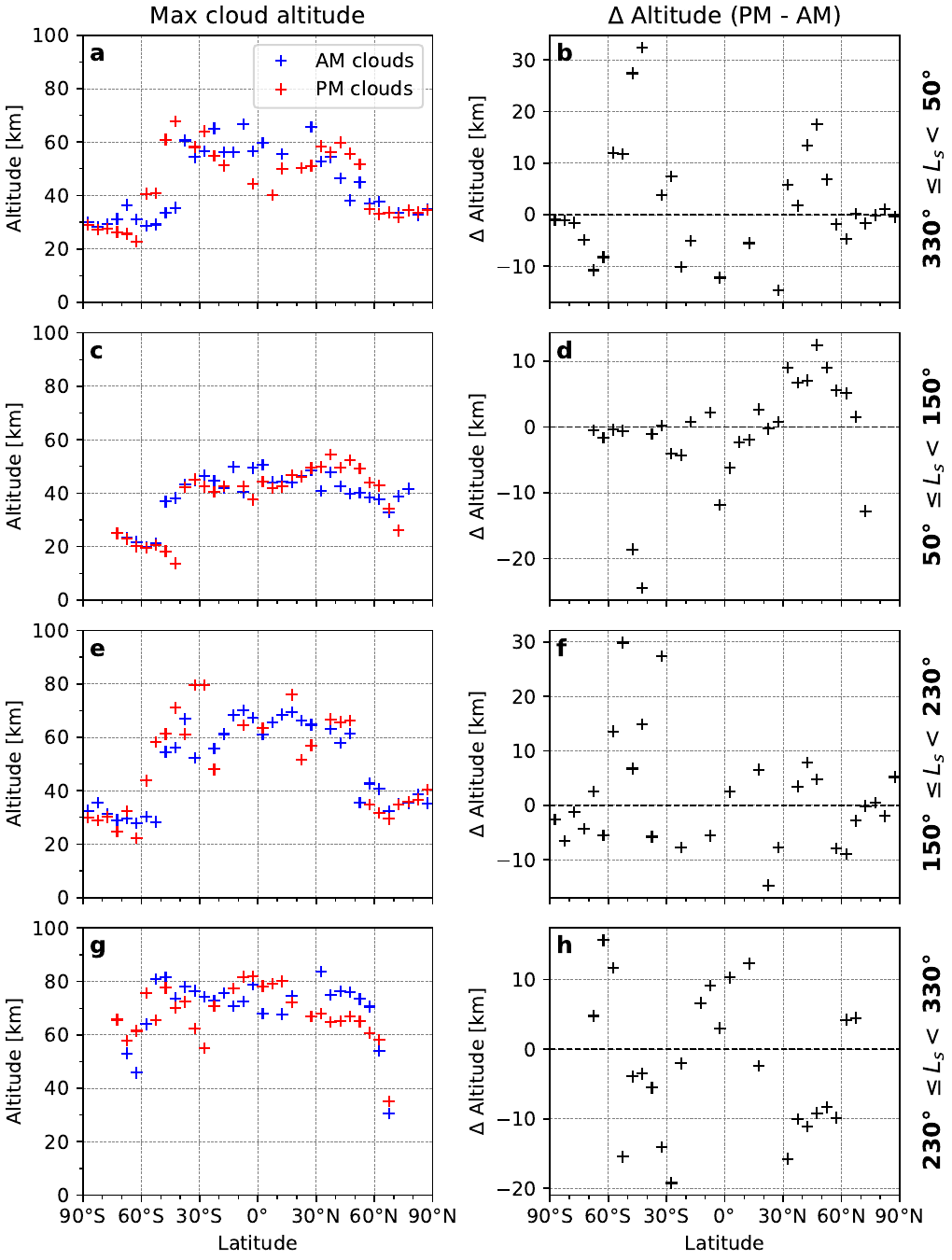}
            \caption{(Left column) Maximum altitude of the Martian water ice clouds retrieved by ACS MIR over the morning (blue) and evening (red) from March 2019 (\ls~=~$0^\circ$, MY 35) to April 2026 (\ls~=~$265^\circ$, MY 38), binned over bins of 5$^\circ$ of latitude (see vertical profiles shown in Figure~\ref{fig:reff_lat_loct}).
            (Right column) Difference of the maximum altitude of the clouds between the evening and the morning, as a function of the latitude.
            Each line represents the profiles grouped by ranges of \ls. 
            }
            \label{fig:cld_alt_max_loct}
        \end{figure}

        Figure~\ref{fig:reff_lat_loct} shows the vertical profiles of the water ice cloud crystal size (\reff) derived from ACS MIR data as a function of the latitude. In order to delineate the latitudinal variations of the cloud properties from their seasonal evolution discussed in section~\ref{sec:ls_variations}, we split the profiles into 4 bins of 80$^\circ$ to 100$^\circ$ of \ls. Plus, we also separate the data acquired in the morning (left column) from the data acquired in the evening (right column), which allows us to characterize the diurnal variation of the cloud properties.
        To highlight the diurnal variation of the altitude of the clouds, Figure~\ref{fig:cld_alt_max_loct} shows in its left column the median of the maximum altitude of the water ice clouds for bins of 5$^\circ$ of latitude, as a function of the latitude for the same \ls{} bins as Figure~\ref{fig:reff_lat_loct}. And the right column shows the difference between the maximum altitude of the clouds observed during the evening and the morning terminator, as a function of the latitude.
        
        One important point to note, and which can be seen in Figure~\ref{fig:distrib_acs}, is that due to the observational constraints of solar occultation, polar latitudes can only be observed around the equinoxes (\ls~$\sim~0^\circ$ and \ls~$\sim~180^\circ$, panels a, b, e \& f of Figures~\ref{fig:reff_lat_loct}, \ref{fig:cld_alt_max_loct} \& \ref{fig:kext_lat_loct}).
        Also, even though the equatorial regions can be observed all year long, due to the near-polar orbit of TGO, the sampling in these regions is more sparse than in the mid-latitudes as well.
        When comparing the local time variations in the following, we take advantage of combining several MYs to increase the statistics, but one should keep in mind that the morning and evening profiles for a given latitude will come from potentially diverse longitudes and \ls{} (within the selected \ls{} range).
        Thus, we will use here the accumulation of data over the four MYs of the mission to discuss average trends in the latitudinal and diurnal variations of the water ice clouds, but we will not be able here to access very localized spatial (longitude) or temporal effects. However, the statistics of the combination of the four MYs for our latitude and \ls{} bins allows us now to access this global evolution of the clouds.

        We observe that, as already noted in \citeA{stcherbinine_2022e} and reported in previous studies \cite[e.g.,]{forget_1999, heavens_2011a, jaquin_1986, montmessin_2006, smith_2013}, the altitude of the Martian aerosols (including water ice clouds) increases when approaching the equator, which results in a bell-shaped distribution of the altitude of the clouds as a function of latitude. The exact shape varies across the Martian year and throughout the day.
        Indeed, while the clouds close to the poles are confined below 40~km around the equinoxes, in the mid-latitudes the higher extent of the water ice clouds rises from $\sim$~60~km for \ls~$\leq$~180$^\circ$ up to $\sim$~80~km during the second half of the year, as discussed in section~\ref{sec:ls_clouds_monitoring}. 

        For \ls~$\leq$~150$^\circ$ (Figure~\ref{fig:reff_lat_loct}, panels a-d), there are some differences between the clouds observed during the morning and the evening: in the Northern hemisphere the altitude of the clouds is higher in the evening compared to the morning, while the opposite is observed to a lesser extent in the Southern hemisphere. 
        Indeed, if the altitude of the polar hoods (clouds at latitudes above 70$^\circ$N or 70$^\circ$S) does not vary by more than 1--2~km, we observe that in the mid-latitudes the clouds in the Northern hemisphere (0$^\circ$--70$^\circ$N) are confined below 50-55~km in the morning (panels a \& c of Figure~\ref{fig:reff_lat_loct})but extend up to 60-65~km in the evening (panels b \& d of Figure~\ref{fig:reff_lat_loct}). This rise is even more prominent around latitudes of 50$^\circ$N around the aphelion (\ls~$\sim$~90$^\circ$), where the maximum altitude of the clouds moves from 40~km in the morning to above 50~km in the evening (panels c \& d of Figure~\ref{fig:cld_alt_max_loct}).
        In the Southern hemisphere, there is more variability among the profiles (which might come from the observational constraints discussed above), making it harder to extract a diurnal trend.
        Yet, we can see that close to the equator (between 30$^\circ$S and 0$^\circ$) the clouds can extend up to 65~km in the morning before \ls~=~50$^\circ$ and up to 50~km between \ls~=~50$^\circ$ and \ls~=~150$^\circ$, while they are observed up to respectively 50 and 43~km in the evening (cf Figures~\ref{fig:reff_lat_loct}~\&~\ref{fig:cld_alt_max_loct}, panels a-d).        
        Thus, if the altitude distribution of the clouds with latitude is merely symmetric in the morning, there is an asymmetry in the evening with clouds observed about 10 to 20~km higher in the Northern hemisphere (0$^\circ$ to 70$^\circ$N) with a peak between 25$^\circ$N and 65$^\circ$N, compared to the other side of the equator (0$^\circ$ to 70$^\circ$S). In addition, the water ice cloud detections at higher altitudes in the evening in the Northern hemisphere are associated with small crystals.

        Between \ls~=~150$^\circ$ and 230$^\circ$ (Figure~\ref{fig:reff_lat_loct}, panels e \& f) it is harder to discuss the diurnal variability due to the lack of data between 20$^\circ$S and 40$^\circ$N in the evening (Figure~\ref{fig:reff_lat_loct}, panel f). Yet, we can still note that the maximum altitude of the clouds shows more variability in the Southern hemisphere, with clouds detected up to $\sim$~15~km higher in the evening between 40$^\circ$S and 70$^\circ$S (Figure~\ref{fig:cld_alt_max_loct}, panels e \& f).
        For \ls~$\geq$~230$^\circ$ (Figure~\ref{fig:reff_lat_loct}, panels g \& h), we observe that the maximum altitude reached by the clouds is constant at about 80~km between 60$^\circ$S and 60$^\circ$N and does not vary much between the morning and evening. 
        However, there are fluctuations of the maximum altitude of the clouds depending on the observed profiles, oscillating between 60 and 80~km (Figure~\ref{fig:cld_alt_max_loct}, panel g), which lead to apparent variations of about $\pm$~10~km in panel~h of Figure~\ref{fig:cld_alt_max_loct}, but that cannot be associated with a clear diurnal trend.
        Plus, we observe that the clouds are mostly concentrated in the upper layers of the atmosphere in the evening, with more sporadic ice detections between 40~km and 60~km compared with the morning observations.
        At higher altitudes, the clouds are less dense, so the column-integrated optical depths for water ice will be lower at the evening terminator compared to the morning terminator in the mid-latitudes, which is consistent with the measurements from the EXI and EMIRS instruments of EMM \cite{atwood_2025}.

        During the northern autumn equinox season (\ls~$\sim$~180$^\circ$, panels e \& f of Figure~\ref{fig:reff_lat_loct}), we observe a sudden decrease in the altitude of the clouds above 70$^\circ$N and below 70$^\circ$S, where the clouds can be detected typically up to $\sim$~80~km in the mid-latitudes, while they are confined below 40~km in the polar regions. Around the northern spring equinox (\ls~$\sim$~0$^\circ$), the polar hood clouds were still confined below 40~km, but the altitude of the clouds decrease further when moving away from the equator so the transition between mid-latitudes and polar regions was smoother.
        This sharp transition could be related with the presence of the polar vortex \cite{alsaeed_2024} that can isolate the mid-latitudes controlled by the Hadley circulation from the polar regions and the polar hoods. Indeed, in the Northern Hemisphere the polar vortex is located around 60$^\circ$N \cite{alsaeed_2024}, which corresponds roughly to the latitude where we observe the transition in our data (Figure~\ref{fig:reff_lat_loct}, panels a, b, e \& f). In the Southern hemisphere, the polar vortex is located around 50$^\circ$S, which matches the delimitation observed for the altitude of the water ice clouds with ACS MIR in the morning around the spring equinox (\ls~$\sim$~0$^\circ$), but is about 20~km closer to the equator than the observations around the autumn equinox (\ls~$\sim$~180$^\circ$).

    \subsection{Aerosols extinction}     \label{sec:lat_kext}
    
        \begin{figure}[htbp]
            \centering
            \includegraphics[width=0.85\linewidth]{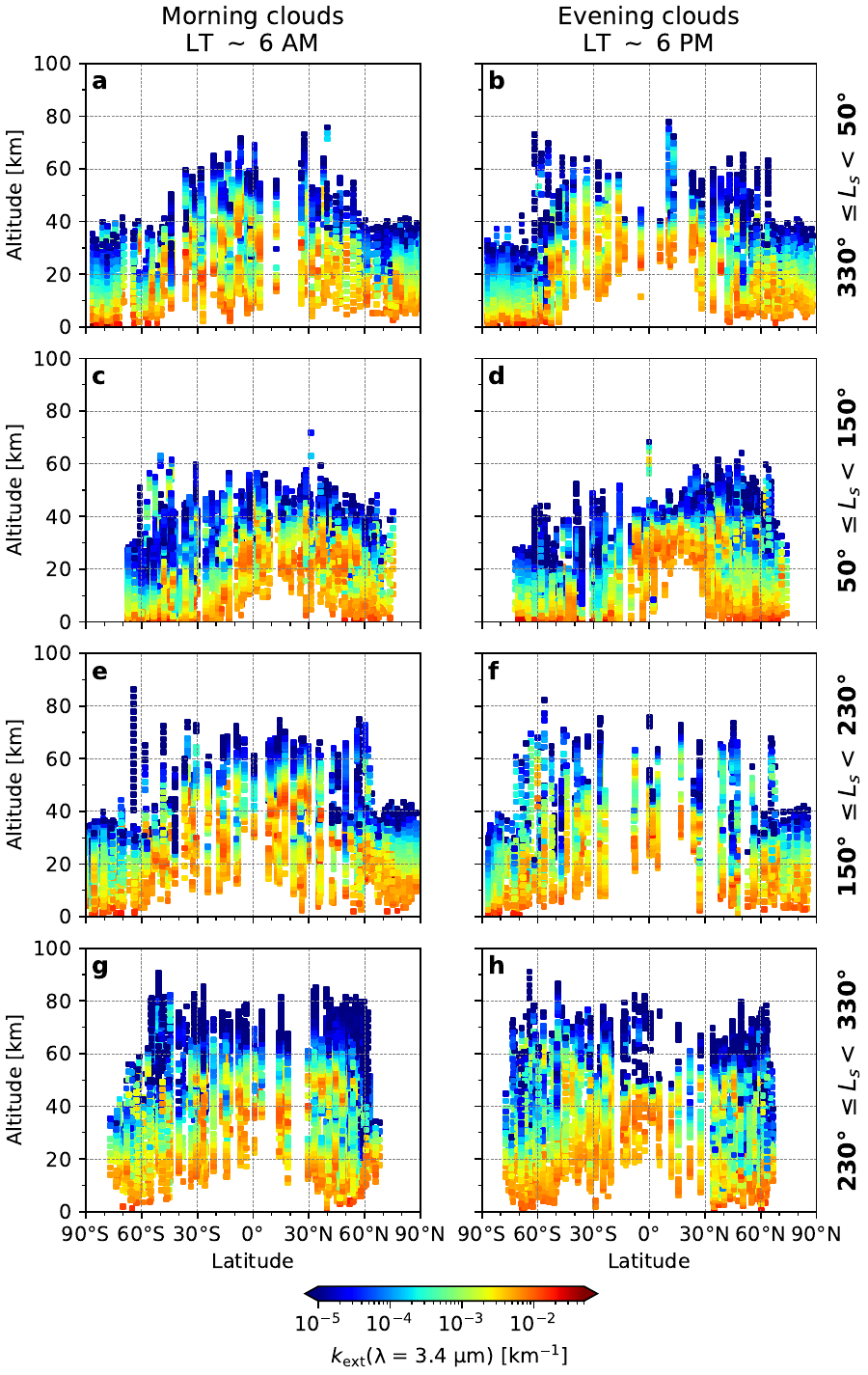}
            \caption{Vertical profiles of the measured extinction of the Martian atmosphere (\kext~=~$\mathrm{d} \tau / \mathrm{d} z$) at 3.4~$\upmu$m as observed by ACS MIR from March 2019 (\ls~=~$0^\circ$, MY 35) to April 2026 (\ls~=~$265^\circ$, MY 38). Each panel represents the profiles grouped by ranges of \ls{} and local time. Panels a, c, e \& g show the profiles acquired between 00:00 and 12:00 (morning clouds), and panels b, d, f \& g show the profiles acquired between 12:00 and 23:59 (evening clouds).
            Note that due to the characteristics of the solar occultation geometry, most of the morning observations are located around 06:00, and most of the evening observations around 18:00.}
            \label{fig:kext_lat_loct}
        \end{figure}

        Similarly, Figure~\ref{fig:kext_lat_loct} shows the vertical profiles of the atmospheric extinction \kext{} at $\lambda$~=~3.4~\mum{} acquired during the morning (left column) and evening (right column) as a function of the latitude, for 4 bins of 80$^\circ$ to 100$^\circ$ of \ls{} over MY~35 to MY~38.

        First, we observe that during the first half of the year, the maximum altitude of the aerosols decreases over the day in the Southern hemisphere, while it increases in the Northern hemisphere, similarly to what was noted for the water ice clouds in Section~\ref{sec:lat_clouds_monitoring} (panels a-d). Plus, we note that the altitudes over which the aerosol content varies over the day are associated with low extinction values (\kext~$<~10^{-4}$~km$^{-1}$). I.e., the diurnal variation of the maximum altitude of the aerosols that can be seen during the first half of the year in the equatorials and mid-latitudes is associated with the disappearance of thin water ice haze above 50~km in the Southern hemisphere during the evening, while it appears in the Northern hemisphere.
        Another striking point is that the profiles show more vertical variability in the morning than in the evening. On panels b \& d, we can see that the higher extinctions are localized within a 10-15~km thick altitude range in the mid-latitudes, and that all profiles acquired under similar latitudes appear to be similar. Yet, the atmospheric extinctions in the same region are much more variable in the morning, with \kext{} values close to $10^{-2}$~km$^{-1}$ spread over a 25~km thick altitude range (panels a \& c).
        Indeed, before dawn, the atmosphere is at its coolest and stably stratified state \cite{smith_2017}, but just after sunrise, the incoming solar radiation heats the surface, leading to the formation of turbulent convection from the surface. Then, around sunset, the atmosphere has been heated up all day and the incoming solar energy flux has decreased, thus the atmosphere has reached a more stable state. 

        For the second half of the year (panels e-h), it is harder to discuss the diurnal variability of the atmospheric extinction due to some data gaps in the midlatitudes in the evening (panel f).
        However, we can see that the extinction profiles show less evolution between the morning and evening observations than around aphelion, as the maximum altitude of the aerosols remains similar in both hemispheres. But we still observe that the atmosphere is more stable in the evening, especially for \ls~$>$~230$^\circ$ (panel h).
        Plus, we also note the presence of a secondary detached layer of aerosols around 40-50~km between 30$^\circ$N and 55$^\circ$N around perihelion, with extinctions going from $\sim~10^{-2}$~km$^{-1}$ below 10~km to less than $10^{-3}$~km$^{-1}$ above 20~km, before rising up to $10^{-2}$~km$^{-1}$ around 40~km.
        In Figure~\ref{fig:reff_lat_loct}, we can see that only the layer above 40~km is identified as water ice, so the lower layer below 20~km can be associated either with dust and/or larger crystals of water ice.

\section{Comparison with the Mars PCM}      \label{sec:pcm_comp}

    \begin{figure}[htbp]
        \centering
        \includegraphics[width=\linewidth]{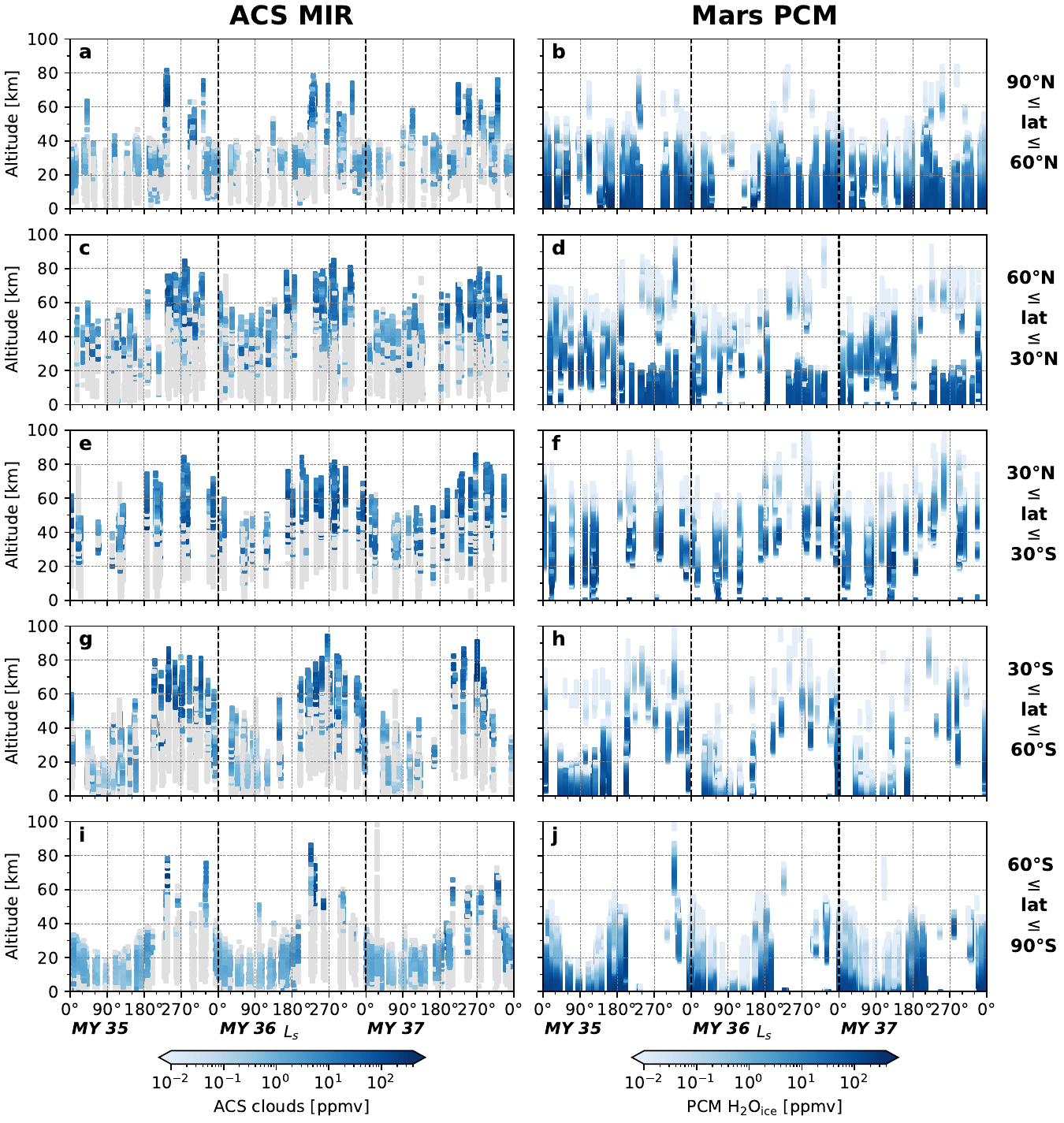}
        \caption{Comparison between the volume mixing ratio of the ACS MIR cloud detections (left) and the water ice clouds predicted by the Mars Planetary Climate Model (right) over MY~35 and MY~37.
        The profiles are filtered by latitude in each panel to decorrelate the seasonal from the latitudinal trends.}
        \label{fig:comp_pcm_ls}
    \end{figure}

    \begin{figure}[htbp]
        \centering
        \includegraphics[width=\linewidth]{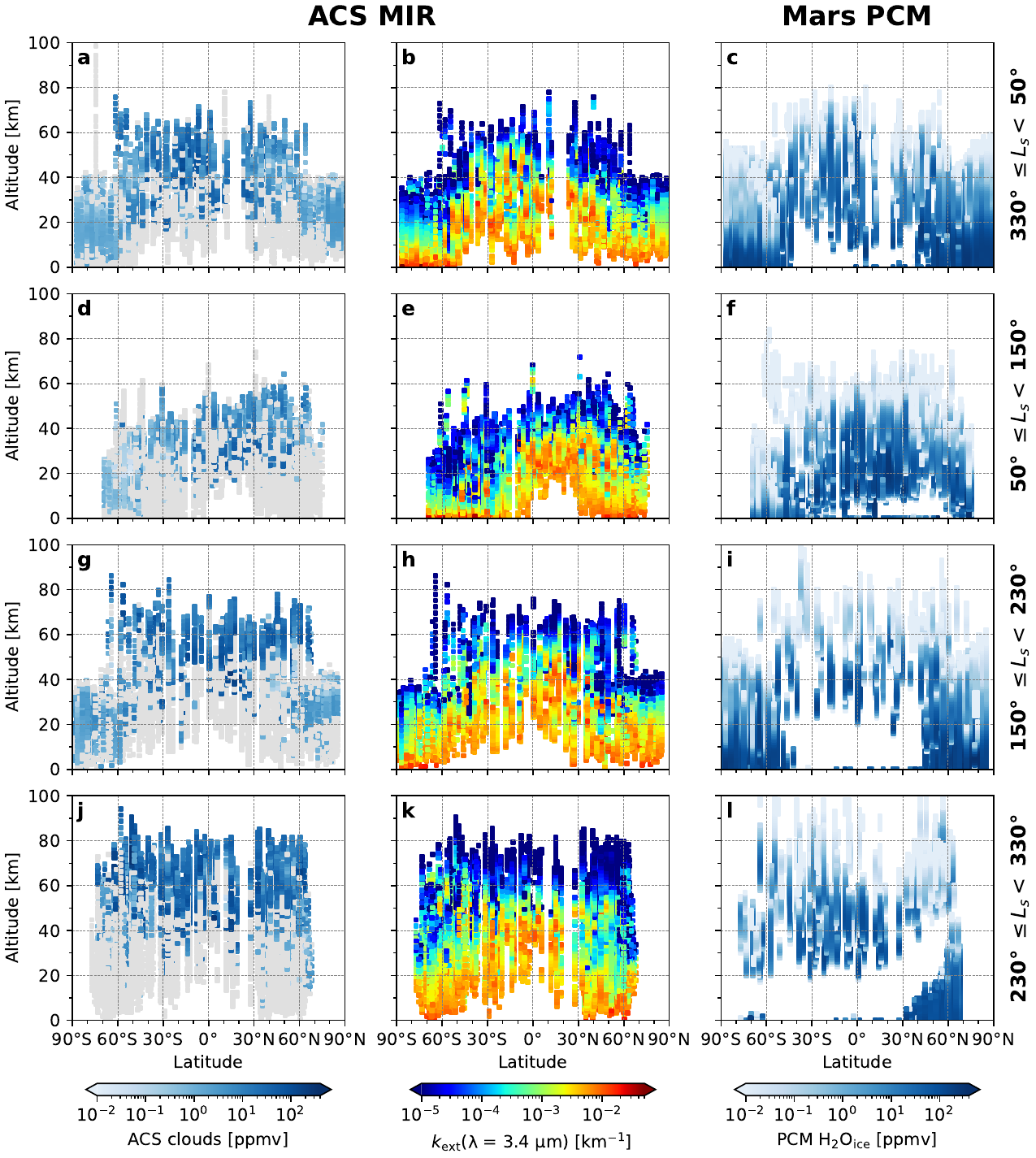}
        \caption{Comparison between the ACS MIR cloud detections in volume mixing ratio (left), atmospheric extinction (\kext) at 3.2~$\upmu$m (middle), and the water ice clouds predicted by the Mars Planetary Climate Model (right) over MY~35 and MY~37.
        The profiles are filtered by \ls{} bins to decorrelate the latitudinal from the seasonal trends.}
        \label{fig:comp_pcm_lat}
    \end{figure}

    In \citeA{stcherbinine_2022e}, we presented a comparison between ACS MIR retrievals of water ice clouds and the predictions from numerical GCM simulations from version~5 of the Mars Planetary Climate Model (PCM) over half of MY~35 \cite{forget_1999, madeleine_2012, montmessin_2002a, navarro_2014a}. It notably showed that the altitudes of the clouds predicted by the PCM were usually about 10~km lower than what was observed by ACS MIR in the polar regions, and up to 20~km lower in the mid-latitudes. 
    This difference in the altitude of the clouds may also have an impact on the estimation of the atmospheric water (H) escape, as clouds play a regulatory role in this process \cite{fedorova_2020a, fedorova_2021, aoki_2022, brines_2026a}. Indeed, the presence of clouds at lower altitudes will impact the vertical distribution of water vapor, whose mixing ratio is higher below the clouds (i.e., below the altitude where the temperature drops below the condensation point of water). And at the same time, it will lower the altitude of the "protection" provided by the water ice clouds against dissociation of water vapor H\textsubscript{2}O molecules and H escape by the incoming solar radiation.
    
    Since that work, version 6 of the PCM has been released, which includes some notable improvements in the representation of the water ice clouds. 
    In particular, the water contact parameter, which controls the efficiency of the nucleation of the water vapor into water ice \cite{maattanen_2014}, is no longer constant in the model but now varies with temperature \cite{naar_2021}.
    Also, one of the main updates of the MPCM in version 6 is the use of a new injection scheme for the atmospheric dust, which provides a much better representation of the vertical distribution of dust in the Martian atmosphere \cite{millour_2024}. This allows for a more physical distribution of potential condensation nuclei for the formation of water ice clouds.
    Plus, with the new dataset for the vertical profiles of water ice clouds derived from ACS MIR observations that we are presenting here, we can now perform comparisons with the predictions of the PCM over three full Martian years (from MY~35 to MY~37) for which we have access to a climatology of the atmospheric dust distribution generated from the combination of several orbital dataset \cite{montabone_2015, montabone_2020, montabone_2024}.
    We ran the Mars PCM for the period of MYs~34-37 and extracted the profiles at the exact time and location of our ACS MIR 
    position 12 observations that have been acquired until the end of MY~37, which corresponds to 1435 vertical profiles, and interpolated them on a 1-km vertical grid from the surface to 100~km to make the comparison with the ACS MIR data easier.
    As the size of the particles has been proven to be challenging to represent in the model, and tends to be larger than the values retrieved in this study as well as in previous ones \cite<e.g.,>[]{clancy_2019, liuzzi_2020, luginin_2020, stcherbinine_2020, stcherbinine_2022e, vincendon_2011, wolff_2003, flimon_2025, stolzenbach_2023a}, we will not discuss here the crystals' size within the clouds in the PCM. Instead, we will focus on the altitude of the clouds through the volume mixing ratio (VMR) of H\textsubscript{2}O ice crystals in the atmosphere, which we will compare with the altitude where we detect clouds with ACS MIR.
    More discussion on the current state and challenges of the representation of the water ice crystal size in the PCM can be found in \citeA{naar_2026}.
    When comparing ACS MIR observations with the PCM, we will consider that a cloud is present in the model when the VMR of water ice is higher than $10^{-2}$~ppmv, as this is the minimum order of magnitude retrieved from our ACS MIR observations where water ice is detected by our algorithm.

    Figure~\ref{fig:comp_pcm_ls} shows the altitude of water ice clouds as predicted by the Mars PCM version~6 over MY~35 to MY~37 as a function of \ls{} for different bins of latitude (right column), next to the corresponding vertical profiles of water ice clouds retrieved from ACS MIR observations (left column).
    First, we can see that version~6 of the PCM performs well overall at reproducing the seasonal variations of the altitude of the water ice clouds across the planet for the three Martian years. In particular, we note that the maximum altitude of the clouds predicted by the model now matches the observations, and is no longer systematically 10-20~km below as in version~5 \cite{stcherbinine_2022e}. One could even note that the PCM profiles sometimes predict the presence of water ice 5 to 10~km above the haze top altitude measured by ACS MIR in the equatorial and midlatitudes, but in these cases the amount of water ice in the atmospheric layers in question does not exceed a few tens of ppbv, which will have a very minor impact.
    Regarding the differences between the model and the observations, the main one appears to be the fact that the PCM can predict the presence of clouds at lower altitudes than what is detected by our algorithm from ACS. In particular, in the polar regions, water ice is predicted to be present down to the surface by the MPCM (panels b \& j of Figure~\ref{fig:comp_pcm_ls}), while it is only detected by ACS above $\sim$~20~km in the Northern hemisphere (panel a) and above 5~km in the Southern hemisphere (panel i). More generally, in the equatorial latitudes, the PCM predicts that the cloud layer extends up to 10~km below the lower altitude where they are detected by ACS MIR (panels e \& f).
    However, this difference might only reflect the known limitations of our retrieval algorithm, which will not be able to confidently constrain the presence of large water ice crystals (\reff~$\>$3-4~\mum), nor that layers where water ice is highly mixed with dust \cite{stcherbinine_2020}, even though they might be associated with high \kext{} values and potentially thick clouds. Indeed, as mentioned before, the size of the water ice crystals increases when going closer to the surface, along with the dust content in the atmosphere, and EMIRS nadir retrievals reported crystal sizes up to several microns \cite{atwood_2024}.
    Also, we observe that above $\sim$~50~km the water ice VMRs retrieved from the ACS MIR observations are higher than the ones predicted by the PCM, even though the model still accurately predicts the presence of clouds at these altitudes. There are two points to consider about this discrepancy, which might be related to the known issue of the condensation of the water ice in the PCM, which notably leads to larger sizes than expected for the water ice crystals \cite{naar_2026}, as the amount of water vapor in the model and its vertical distribution matches the ACS MIR observations \cite{rossi_2022, vals_2022a}.
    First, as the density of the Martian atmosphere decreases from $10^{17}$~molecules/cm$^{3}$ below 10~km to $10^{15}$~molecules/cm$^{3}$ at 55~km and $10^{14}$~molecules/cm$^{3}$ at 80~km, the same difference in terms of number density of the water ice crystals will have a stronger impact at higher altitude.
    Also, as the PCM is known to tend to predict too large water ice crystals \cite{naar_2026}, it is also harder to condense large water ice crystals when the altitude increases, so it may impact the total amount of water ice that can be condensed. 

    Figure~\ref{fig:comp_pcm_lat} shows the vertical profiles of water ice clouds and atmospheric extinction coefficient \kext{} at 3.4~\mum{} measured by ACS MIR (left and middle columns) side-by-side with the vertical profiles of water ice abundance predicted by the MPCM (right column) as a function of latitude, for four different bins of \ls.
    Similarly to what has been noted for the seasonal variations in Figure~\ref{fig:comp_pcm_ls}, we can see that the MPCM predictions provide a good match with the observations for the altitude of the water ice clouds and their latitudinal trend, while showing the presence of clouds down to the surface in the polar regions, whose lower layers are not identified as water ice by ACS MIR.
    An interesting point is the presence every year around perihelion of two distinct cloud layers between latitudes of 30$^\circ$N and 60$^\circ$N in the MPCM: one from the surface to 20~km, and a second one between 40~km and 90~km (Figure~\ref{fig:comp_pcm_ls} panel d), but only the upper one is showing up in the ACS MIR retrievals (Figure~\ref{fig:comp_pcm_ls} panel c).
    By looking at the latitudinal cross-section in Figure~\ref{fig:comp_pcm_lat}, we can see that these two layers in the MPCM (panel l) are respectively the equator-ward extension of the polar hood clouds for the lower layer, and the Northern part of the main cloud layer present mostly between 20 and 80~km in the midlatitudes. Thus, the upper layer is associated with the downward part of the inter-hemispheric Hadley cell \cite{barnes_2017}, when the cold air gets closer to the surface and leads to condensation of the atmospheric water into clouds. The lower layer is the extension of the polar hoods, confined around the North Pole by the polar vortex \cite{alsaeed_2024}.
    Also, if clouds are detected by our algorithm in the ACS MIR observations only above 40~km, and not below 20~km between 30$^\circ$N and 60$^\circ$N (panel j), we can still see that these two distinct layers are present in the extinction profiles (panel k). This means that the two layers are indeed observed by ACS, even though the lower one can be attributed to either large water ice crystals and/or the presence of dust particles. So the comparison with the PCM here will lead us to interpret it as mostly large water ice crystals, which will be present below 20~km in the polar regions, and which is also consistent with the fact that we do not report much clouds with ACS below $\sim$~10-20~km above 60$^\circ$N either (panels g \& j), even though these altitudes exhibit high extinction values (panels h \& k) and the PCM predict the presence of water ice (panels i \& l).

    \begin{figure}[htbp]
        \centering
        \includegraphics[width=\linewidth]{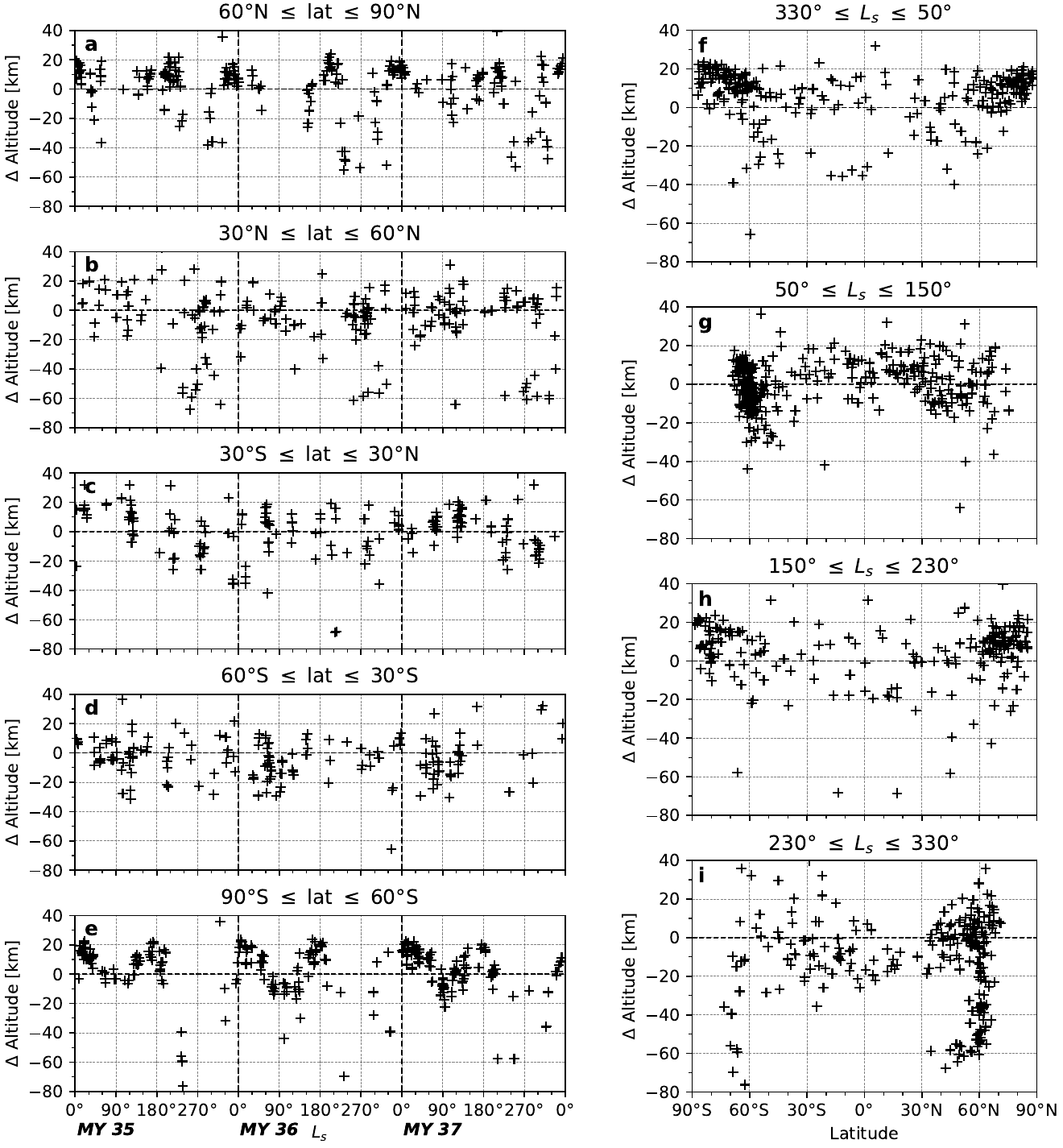}
        \caption{Difference between the maximum altitude of the clouds predicted by the MPMC and the ones observed by ACS MIR ($\Delta = \text{MPCM} - \text{ACS}$) over MYs 35 to 38, shown as a function of \ls{} for 5 bins of 30$^\circ$ of latitude (a-e), and as a function of the latitude for 4 bins of 90$^\circ$ of \ls{} (f-i).
        The maximum altitude for the clouds in the MPCM is defined here as the higher altitude where the concentration of water ice in the atmosphere reached $10^{-2}$~ppmv.
        Statistics of for each panel are presented in Table~\ref{tab:res_comp_alt_pcm_acs}.}
        \label{fig:comp_alt_pcm_acs}
    \end{figure}

    \begin{table}[htbp]
    \caption{Statistics of the difference between the maximum altitude of the clouds predicted by the MPCM and observed by ACS MIR, corresponding to the panels shown in Figure~\ref{fig:comp_alt_pcm_acs}.}
    \centering
    \begin{tabular}{l c c c}
        \hline
          & Average [km] & Median [km] & $\sigma$ [km] \\
        \hline
        \multicolumn{4}{c}{Latitude bins}\\
        \hline
        90$^\circ$N $\leq$ lat $\leq$ 60$^\circ$N & 2   & 8     & 18 \\
        60$^\circ$N $\leq$ lat $\leq$ 30$^\circ$N & -7  & -2    & 22 \\
        30$^\circ$S $\leq$ lat $\leq$ 30$^\circ$N & 0   & 3     & 17 \\
        60$^\circ$S $\leq$ lat $\leq$ 30$^\circ$S & -3  & -4    & 15 \\
        90$^\circ$S $\leq$ lat $\leq$ 60$^\circ$S & 3   & 7     & 16 \\
        \hline
        \multicolumn{4}{c}{\ls{} bins}\\
        \hline
        330$^\circ$ $\leq$ \ls{} $\leq$ 50$^\circ$  & 6    & 10   & 14 \\
        50$^\circ$ $\leq$ \ls{} $\leq$  150$^\circ$ & -1   & -1   & 13 \\
        150$^\circ$ $\leq$ \ls{} $\leq$ 230$^\circ$ & 5    & 8    & 16 \\
        230$^\circ$ $\leq$ \ls{} $\leq$ 330$^\circ$ & -13  & -8   & 24 \\
        \hline
    \end{tabular}
    \label{tab:res_comp_alt_pcm_acs}
    \end{table}

    For a more quantitative comparison between the Mars PCM and our ACS MIR observations, Figure~\ref{fig:comp_alt_pcm_acs} shows the difference between the maximum altitude of the clouds predicted by the MPCM and the maximum altitude where water ice is detected by ACS MIR, as a function of \ls{} (panels a-e) and latitude (panels f-i), for the same \ls{} and latitude bins used in Figures~\ref{fig:comp_pcm_ls} \& \ref{fig:comp_pcm_lat}. For this purpose, we define the upper boundary of the clouds in the MPCM as the higher altitude of the profile where the amount of water ice reached $10^{-2}$~ppmv, as this corresponds to the order of magnitude of the minimum value of the water ice VMR retrieved from ACS MIR where clouds are detected by our algorithm. For each panel, the average, median, and standard deviation ($\sigma$) of the difference MPCM-ACS are shown in Table~\ref{tab:res_comp_alt_pcm_acs}.
    We can see that the major discrepancies are located in the second half of the year and for latitudes between 40$^\circ$N and 70$^\circ$N, where the MPCM predicts clouds at much lower altitudes than are observed by ACS MIR (up to 60~km below), which corresponds to the discrepancies noted above with the low-altitude polar hood clouds that are not detected by ACS MIR, while it sees the high-altitude hazes associated with the Northern extent of the Hadley cell.
    The other noticeable trend that is observed in Figure~\ref{fig:comp_alt_pcm_acs} is in the polar regions (panels a \& e): the MPCM systematically predicts clouds up to 20~km higher around the equinoxes (\ls~$\sim$~0$^\circ$ and \ls~$\sim$~180$^\circ$), while in the Southern hemisphere they are predicted lower by $\sim$~10~km around aphelion (\ls~$\sim$~90$^\circ$).
    Apart from that, we can see in Table~\ref{tab:res_comp_alt_pcm_acs} that the altitudes of the clouds observed by ACS MIR and predicted by the MPCM are, on average, within only a few km difference (except for the polar hood case described above), with a standard deviation of the points lower than $\sim$~20~km, especially in the equatorial and mid-latitudes during the aphelion season.
    
\section{Conclusion}    \label{sec:conclusion}

    In this article, we present the results of a monitoring program of the properties of the Martian water ice clouds for (optical) IR SO measurements by the ACS MIR instrument onboard the ExoMars TGO. These observations probe the clouds as a function of altitude, \ls, and latitude over more than four Martian Years, from MY~34 (\ls~=~163$^\circ$) to MY~38 (\ls~=~285$^\circ$).
    Based on the methodology developed and demonstrated on the first data returned by the mission \cite{stcherbinine_2020, stcherbinine_2022e}, the analysis of this new dataset provides a complete climatology of vertical profiles of the properties of Martian water ice clouds at dawn and dusk with a vertical resolution of a few kilometers spanning over several MYs, including a Global Dust Storm (GDS) in MY~34, that can be compared with the predictions of state-of-the-art climate model: version~6 of the Mars PCM.

    Overall, we observe that upper-tropospheric water ice clouds (at altitudes between 20 and 40~km) with a median particle size \reff~$\sim$~0.4-0.5~\mum{} dominate around aphelion (\ls~$\sim$~90$^\circ$), whereas mesospheric clouds (altitudes between 40 and 70~km) with a median particle size \reff~$\sim$~0.3-0.4\mum{} dominate around perihelion (\ls~$\sim$~270$^\circ$).

    The main results of this study are summarized below:
    \begin{itemize}
        \item Water ice clouds are detected in 90\% of the ACS MIR observations used in this study.
        \item MYs 35 to 38 (years without GDS) all exhibit the same sinusoidal pattern for the altitude of the clouds in the mid-latitudes, with clouds confined below 50~km at aphelion but extending up to 80~km at perihelion.
        \item The repeatability of the clouds' seasonal pattern over the years highlights the specificity of the GDS that occurred in MY~34, with clouds observed 20~km higher than their usual altitude for a given size of crystals at the same \ls, and which is the only time where clouds have been detected up to 100~km.
        \item During the first half of the year, in the aphelion season, the altitude of the clouds increases in the evening in the Northern hemisphere by 10-15~km, while it decreases in the Southern hemisphere by 5-10~km.
        \item There is a sharp transition around latitudes of 60$^\circ$N/S, where the altitude of the clouds drops by 20 to 40~km from the mid-latitudes to the polar regions, corresponding to the edge of the inter-hemispheric Hadley cell, at the contact with the Polar vortex and Polar Hoods clouds.
        \item Comparison between the ACS MIR retrievals and the predictions of version~6 of the Mars PCM shows a good agreement for the altitude of the clouds over MYs~35-37 (less than 10~km in average), which is an improvement compared to version~5 which used to predict clouds about 20~km lower than where they are observed. The Mars PCM now even succeeds in reproducing the presence of multiple separated layers that can be observed by ACS MIR.
    \end{itemize}

%
%

\section*{Open Research Statement}

Raw ACS data are available on the ESA PSA at \url{https://psa.esa.int}. ACS MIR level 2B data are available on the LATMOS servers, as described at \url{https://acs.projet.latmos.ipsl.fr/en/data}.
Derived particle size and atmospheric extinction vertical profiles can be found in \citeA{stcherbinine_2026c}.

\section*{Conflict of Interest disclosure}
The authors declare there are no conflicts of interest for this manuscript.

\section*{Acknowledgements}
ExoMars is a space mission of ESA and Roscosmos. The ACS experiment is led by IKI Space Research Institute in Moscow. 
The project acknowledges funding by Roscosmos and CNES.
Science operations of ACS are funded by Roscosmos and ESA.
Science support in IKI is funded by Federal agency of science organization (FANO).
A. S. also acknowledges funding by CNES.

%
%

\bibliography{bibliography.bib}

%
%
%
%
%

\end{document}